\documentclass{ws-ijmpa}

\def\wsdraftnote{}

\usepackage{cite}
\usepackage{xcolor}
\usepackage{amsmath,amssymb,mathtools}
\usepackage[verbose,hypertexnames=false]{hyperref}
\usepackage{bm}
\usepackage{booktabs}
\usepackage{tikz}
\usetikzlibrary{decorations.pathmorphing,decorations.markings}
\usetikzlibrary{arrows.meta,positioning,calc}
\usepackage{array}
\usetikzlibrary{shapes.geometric,fit}
\definecolor{ietlagoon}{RGB}{0, 216, 180}
\definecolor{veriforest}{RGB}{0, 80, 40}
\definecolor{revred}{RGB}{153, 0, 0}
\hypersetup{colorlinks=true,linkcolor=veriforest,citecolor=ietlagoon,urlcolor=revred}

\makeatletter
\renewcommand\paragraph{\@startsection{paragraph}{4}{\z@}%
  {12pt \@plus 3pt \@minus 2pt}{-.5em}{\paragraphfont}}
\makeatother

\begin{document}

\markboth{P. Vanhove}{From Scattering Amplitudes to Geometry}
\catchline{}{}{}{}{}
\title{From Scattering Amplitudes to Geometry:\\ Periods and Feynman Integrals
in Classical Gravity\footnote{Review article based on lectures delivered at the
\textit{Advanced Summer School in Quantum Field Theory and Quantum Gravity},
ICISE, Quy Nhon, Vietnam, June 8--21, 2025.
\url{https://indico.in2p3.fr/event/35256/}}} \author{Pierre
Vanhove\footnote{LAPTH-060/26 ---ORCID:
\url{https://orcid.org/0000-0001-5115-4788}}} \address{Institut de Physique
Th\'eorique,\\ Universit\'e Paris-Saclay, CEA, CNRS, F-91191 Gif-sur-Yvette
Cedex, France\\
Laboratoire d’Annecy-le-Vieux de Physique Th\'eorique (LAPTh), CNRS and Universit\'e
Savoie Mont-Blanc, Annecy, 74940, France}
\date{3 December 2026}

\maketitle

\begin{abstract}

The post-Minkowskian expansion of classical gravity observables has become a
natural meeting point for scattering amplitudes, effective field theory and
gravitational-wave physics. After reviewing how classical observables are
extracted from amplitudes in Einstein gravity, we develop a geometric
perspective on the Feynman integrals underlying post-Minkowskian observables.

The impulse through fifth post-Minkowskian order provides the central example:
although many graph topologies contribute, their integral sectors are governed
by only a handful of inequivalent period geometries, among them K3 surfaces and
Calabi--Yau threefolds beyond the polylogarithmic sectors. We review these
structures and discuss how motivic periods, twisted cohomology and
geometry-adapted master-integral bases can make algebraic geometry predictive
in high-order classical gravity.
\end{abstract}

\tableofcontents
% -------------------------------------------------------------
\section{Introduction: gravity as a precision problem}
% -------------------------------------------------------------

The scattering of two massive bodies in general relativity provides a
clean testbed for classical gravitational dynamics. Unlike the
bound two-body problem, scattering is formulated directly in terms of asymptotic
states and is therefore naturally compatible with the language of relativistic
scattering amplitudes. At the same time, the scattering angle and momentum
impulse are gauge-invariant observables that can be related to the conservative
dynamics of bound systems and to effective-one-body
descriptions~\cite{eob,Damgaard:2021rnk,Bjerrum-Bohr:2022blt,Cardoso:2026bfr}.

The post-Minkowskian (PM) expansion organizes this problem as a perturbative
expansion in Newton's constant,
\begin{equation}
{\cal O}=\sum_{n\geq 1}G_N^n\,{\cal O}^{(n)},
\end{equation}
while keeping the relative velocity arbitrary. At fixed PM order, the problem is
therefore fundamentally relativistic rather than non-relativistic. This makes PM
theory complementary to the post-Newtonian expansion, which instead organizes
the dynamics in powers of the velocity, and to the self-force expansion, which
organizes it in powers of the mass ratio.

The modern amplitude approach has turned the PM expansion into a systematic
quantum-field-theoretic calculation. Classical information is extracted from
scattering amplitudes using an appropriate soft-momentum limit, unitarity and
generalized cuts, worldline effective field
theory~\cite{Mogull:2020sak,Jakobsen:2022psy,Kalin:2026txf}, and the exponential
representation of the $S$-matrix~\cite{Damgaard:2021ipf,Damgaard:2023ttc}. Integration-by-parts
reduction and differential equations then reduce the resulting multiloop problem
to a finite set of master integrals.

One distinction worth making here concerns the exponential representation
$\hat S=\exp(i\hat N/\hbar)$, which organizes the separation between
genuinely new classical contributions and iterations of lower-order
interactions. The operator $\hat N$ is defined by the $S$-matrix itself.
It is distinct from the gravitational eikonal, which is extracted by
exponentiating the classically enhanced contributions to the elastic
amplitude in impact-parameter space. The two constructions have
different definitions and no general operator-level identification,
although their leading classical contributions agree through 2PM.
The Magnus expansion, often used to compute $\hat N$, is a
computational method rather than its definition. We return to these
distinctions in Secs.~\ref{sec:Noperator} and~\ref{sec:magnusworldline}.

At first sight the number of integrals grows prohibitively with the PM order.
The point developed in this review is that their analytic complexity stays far
below their diagrammatic complexity: the kinematics of classical scattering is
so constrained that the integrals define periods of algebraic varieties, and
their maximal cuts, Baikov polynomials and Symanzik representations reduce to
a small collection of geometric building blocks. One can then ask not only how
such a large set of integrals is evaluated, but:
\begin{quote}
\emph{Which geometries occur, how many inequivalent geometries are there, and how do these geometries organize the function space of the physical observable?}
\end{quote}

Answering this question suggests classifying integral sectors by a
\emph{geometric fingerprint}: a collection of data built from the
maximal-cut variety, Picard--Fuchs system, singular locus, period
basis and monodromy of the relevant period problem. These data are
not all invariant under changes of basis or kinematic parametrization,
so the fingerprint should be understood modulo the corresponding
equivalences. We return to this classification principle explicitly
in the concluding section.

At high PM order this question becomes concrete. Counting diagrams is not
counting the classical problem: the four-loop topologies that
could in principle contribute to a 5PM amplitude vastly outnumber the
set carrying independent classical information, and the count is in any
case formalism-dependent: in the worldline formulation, where the
classical limit is built in from the outset and the massive bodies are
described by background
trajectories~\cite{Mogull:2020sak,Jakobsen:2022psy}, the
amplitude-level enumeration has no direct counterpart. What is
meaningful, and what this review is about, is the number of integral
sectors requiring an independent geometric analysis and the number of
inequivalent period geometries they realize. At 5PM the latter is
small: two Calabi--Yau threefold geometries and two K3
surfaces~\cite{klemm2024,brammer2025,Driesse:2024feo}.

The remainder of the paper develops this compression principle in detail.
Section~\ref{sec:ampobs} establishes the amplitude-to-observable map and the
classical limit, and Sec.~\ref{sec:regge} summarizes what is known in the
high-energy (Regge) regime, where the PM expansion is not uniform.
Section~\ref{sec:geometry} identifies the algebraic geometry of
the surviving integrals through maximal cuts, Baikov representations,
Picard–Fuchs equations and Newton polytopes. Sections~\ref{sec:4pm}
and~\ref{sec:5pm} work through the 4PM and 5PM examples explicitly.

The 5PM classification also illustrates why this geometric viewpoint must be
applied with some care. The topology counts and the geometrically distinct cases
refer to classified integral sectors, not to many independent contributions to a
physical observable. At the level of the observable, regions, iterations,
infrared subtractions and matching contributions have to be combined.
Consequently, a geometry may be present in an intermediate integral sector and
yet cancel from the final conservative quantity~\cite{brammer2025,Driesse:2026qiz}.
This distinction between \emph{integral geometry} and \emph{observable geometry}
is essential when interpreting the appearance of K3 and Calabi--Yau geometries
at high PM order.

The resulting perspective is therefore one of geometric compression
rather than geometric replacement of the amplitude calculation.
Integration-by-parts reduction remains central, but geometry can
provide information before and during the reduction: it can identify
candidate period sectors, constrain the differential system, suggest
adapted master-integral bases and help organize the function space of
the final answer. The review develops these ideas from the classical
amplitude construction through explicit 4PM and 5PM examples and
finally to twisted periods, where dimensional regularization leads
naturally to a broader cohomological framework. The geometric
vocabulary used throughout is collected, together with a worked
elementary example, in Sec.~\ref{sec:orientation}; a reader coming from
either the gravitational or the mathematical side may wish to start
there.

The main message is that high-order classical gravity is naturally a problem at
the intersection of scattering theory, effective field theory, multiloop
integration and algebraic geometry:
\begin{multline*}
\text{classical gravity}
\longleftrightarrow
\text{scattering amplitudes}
\longleftrightarrow
\text{Feynman periods}\cr
\longleftrightarrow
\text{algebraic geometry}
\end{multline*}

\medskip

In the text we will use the terminology of ``integral geometry'' to denote the
algebraic variety, period variation, or equivalent cohomological data
controlling an individual integral sector of the various amplitude computations.
It should be distinguished from the geometry of the final physical observable,
which emerges only after the relevant integral sectors and physical
contributions have been combined, and which determines the class of special
functions needed to express the analytic result.

\medskip

Two scope limitations up front. First, the primary
focus is the scattering regime. Bound dynamics enter only as complementary
applications or consistency checks, and we do not attempt a systematic review of
the bound-state problem. Second, we treat the massive bodies as pointlike and do
not include finite-size effects; such effects can be addressed with the methods
described here, but they are far less systematically understood~\cite{sagex2}.
Finite-size effects are described by higher-multipole worldline operators
constructed from the curvature and the spin. Their Wilson coefficients encode
the internal structure of the compact object. The central EFT problem is to
determine these coefficients for a given object, such as a neutron star or a
black
hole~\cite{porto2016,Levi:2018nxp,Correia:2026utp,Bjerrum-Bohr:2026eff}.
For black holes this identification has now been carried through $O(G_N^5)$.
Matching four-loop worldline computations of gravitational-wave scattering to
black-hole perturbation theory sets the static tidal coefficients of a
Schwarzschild black hole to zero~\cite{brunello2026g5}, and fixes a Kerr
worldline action through the same order, counting each power of the spin,
bounded by $G_Nm^2$ for a black hole, as one power of $G_N$. This action
contains operators up to quadratic order in the curvature and quartic order in
the spin~\cite{bautista2026kerrG5}; one order higher, the same matching would
fix the effective description of Kerr black holes beyond quartic order in spin.
Besides time-reversal-odd operators describing absorption at the horizon, the
matching fixes nonzero Wilson coefficients of conservative operators quadratic
in both spin and curvature. Their relation to the vanishing static Love numbers
of black holes remains unclear~\cite{bautista2026kerrG5}. These operators enter
binary black-hole scattering at 4PM and
quadratic order in spin, that is at $O(G_N^6)$ when spin is counted as above.
That order has recently been reached for generic compact bodies with aligned
or antialigned spins, extending the
linear-in-spin results~\cite{jakobsen2023spin4pm,gonzo2026softwqft}, with the
spin-tidal coefficients set to zero for Kerr black holes on the basis of static
matching~\cite{ahmed2026spin4pm}.
The relation between this static matching and the scattering-based matching
of~\cite{bautista2026kerrG5} requires an explicit comparison of the operator
bases and matching conventions. Such a comparison would clarify whether the
different coefficient assignments lead to different physical predictions.

% -------------------------------------------------------------
\section{Perturbative expansions and all-order classical constructions}
% -------------------------------------------------------------

The scattering of two massive bodies of masses $m_1$ and $m_2$ in general relativity can be organised in three different ways~\cite{Bjerrum-Bohr:2022blt}.

For a binary of total mass $M=m_1+m_2$, a typical post-Newtonian (PN)
expansion organizes the bound dynamics in powers of
$v$, with powers of $G_N M/r$ assigned the same order through
the virial theorem scaling
\begin{equation}
 \frac{G_NM}{r}\sim v^2\ll 1,
\end{equation}
and is especially effective during
the early inspiral~\cite{blanchet}. It takes the schematic form
\begin{equation}
 {\cal O}=\sum_{n,m\geq0}G_N^n  v^m {\cal O}_{\rm PN}^{(n,m)}(m_1,m_2;v).
\end{equation}
Dimensional regularisation also produces logarithmic terms in $v$
at higher orders~\cite{blanchet}.

The post-Minkowskian (PM) expansion keeps the velocity exact and
writes an observable schematically as 
\begin{equation}
 {\cal O}=\sum_{n\geq1}G_N^n {\cal O}_{\rm PM}^{(n)}(m_1,m_2;\gamma),
\end{equation}
where
\begin{equation}
  \gamma:=\frac{p_1\cdot p_2}{m_1m_2 }=\frac{1}{\sqrt{1-v^2}},
\end{equation}
is the relativistic factor expressed in terms of the relative velocity of the
 two massive bodies of respective momenta and masses $(p_1,m_1)$ and
 $(p_2,m_2)$. The terminology $n$PM means that the contribution is of order
 $G_N^n$. A tree-level amplitude gives the 1PM interaction, one-loop amplitudes
 give 2PM, and in the classical sectors the $L$-loop amplitude is associated
 with $(L+1)$PM order. At fixed PM order, the corresponding PN expansion may be
  obtained by expanding the exact velocity dependence at small velocity,
  allowing for leading negative powers and logarithmic terms:
\begin{equation}
    {\cal O}_{\rm PM}^{(n)}(m_1,m_2;\gamma)
    \sim\sum_{k\geq k_{\min}}\sum_{r\geq0}
    v^k(\log v)^r\,{\cal O}_{\rm PN}^{(n;k,r)}(m_1,m_2)\,.
\end{equation}
The lowest power $k_{\min}$ and the logarithmic terms depend on the
observable and the PM order.
The PM coefficient is a function of the relativistic kinematics through the
single essential dimensionless variable $\gamma$; the remaining mass and
momentum-transfer dependence is fixed by dimensional analysis and by the
observable under consideration~\cite{Bjerrum-Bohr:2022blt,kalin}.

Dimensional analysis and the structure of the classical limit strongly
constrain the mass dependence of PM observables. In sectors where a
given observable is polynomial in $m_1$ and $m_2$, this structure can
be exploited to relate generic mass-ratio information to probe-limit
data. The precise degree and normalization are observable-dependent;
we therefore use mass polynomiality only when it has been established
for the quantity under consideration~\cite{bini2021}. Polynomiality is
not universal: it is a property of specific conservative sectors and
need not hold once dissipative or horizon-absorption effects are
included, where tail and memory contributions can introduce
non-analytic mass-ratio dependence (for instance logarithms of $\nu$)
that a naive polynomial ansatz would miss. Mass polynomiality should
therefore be treated as an input to be checked sector by sector rather
than as a generic property of PM observables.
By contrast, the WQFT Feynman rules make the vacuum $N$-matrix element polynomial in the
masses also when radiative contributions are included, whereas the 4PM
scattering angle loses polynomiality through the recoil factor in the
centre-of-mass frame~\cite{gonzo2026softwqft}.

The self-force (SF) expansion uses the symmetric mass ratio
\begin{equation}
 \nu=\frac{m_1m_2}{(m_1+m_2)^2},
\end{equation}
with $\nu\simeq m_1/m_2\ll1$ in the extreme mass-ratio regime when $m_1\ll m_2$.
One can then organise an observable as
\begin{equation}
 {\cal O}=M^w\sum_{k\geq0}\nu^k {\cal O}_{k\mathrm{SF}}(\gamma),
\end{equation}
where $w$ depends on the mass dimension of the operator $\mathcal{O}$. The
leading term, 0SF, describes a test body moving in the exact field of the heavy
source. The 1SF and 2SF sectors provide successive finite-mass-ratio
corrections. Notice that the coefficients ${\cal O}_{k\mathrm{SF}}(\gamma)$ are
functions of the relativistic factor $\gamma$.

The three expansions may be combined. A PM calculation at fixed loop order can
be further expanded at small velocity to compare with PN results, or at small
mass ratio to compare with self-force calculations. This interplay has become
one of the strongest consistency checks on high-order classical
calculations.

% -------------------------------------------------------------
\subsection{Perturbative expansions and classical resummation}\label{sec:pmresum}

The PM expansion differs structurally from a generic perturbative
expansion in a coupling. A perturbative series in a coupling may be asymptotic,
convergent only in a finite domain, or the local expansion of an exact function
defined by other means. Classical general relativity adds an important
structural feature: after a suitable choice of variables, the field equations
can be written with the dependence on $G_N$ explicit, so that one can ask
whether a formal PM expansion is the Taylor expansion of an underlying classical
solution or observable. The existence and nonlinear stability of weak-field
spacetimes establishes the classical solution itself, but does not by itself
constitute a convergence theorem for the associated PM expansion. This
distinction is essential when discussing all-order classical results.

Accordingly, three notions should be kept separate:
\begin{multline*}
\text{convergent PM expansion}
\neq
\text{resummed/asymptotic representation}
\cr\neq
\text{exact classical observable}.
\end{multline*}
This distinction is illustrated with the following example.
The geometric series $1/(1-g)=\sum_{n\geq0}g^n$ is an example of the first
notion: the Taylor series converges to the exact function inside its
radius of convergence. By contrast, the factorially divergent series
$\sum_{n\geq0}(-g)^n\,n!$ does not converge for any $g\neq0$, yet it is
the asymptotic expansion as $g\to0^+$ of the Borel-resummed
function $\int_0^\infty dt\,e^{-t}/(1+gt)=\Gamma(0,1/g)\exp(1/g)/g$,
which is finite for $g>0$.
Here $\Gamma(0,z)=\int_z^\infty e^{-t}dt/t$ is the incomplete Gamma function.
An asymptotic representation
can still resum to an exact classical observable even though the
original series itself is divergent. Classical PM observables can in
principle realize either behavior, or a mixture of the two in different
kinematic regimes, and the three notions above should not be conflated.
A general theorem establishing convergence of the two-body PM series
at fixed physical kinematics to all orders in $G_N$ is not currently
available.\footnote{
  The early analysis of Christodoulou and Schmidt~\cite{christodoulouschmidt1979} of
  convergent and asymptotic iteration
schemes in general relativity already shows that different
perturbative constructions can have qualitatively different analytic
behavior. 
}
Long-range interactions,
logarithmic terms, radiation reaction and critical-orbit singularities
can restrict the domain of analyticity. What is nevertheless possible
in important cases is an exact or all-order classical representation
that contains infinitely many PM coefficients. The Schwarzschild
metric and its geodesic observables provide the simplest examples. In
the test-body limit, the exact scattering angle is a function of the
relevant dimensionless couplings, and its PM expansion is simply its
weak-field expansion. The cubic amplitude construction discussed below
realizes the same principle in a different organization.

Recent work makes the relation between bound and
scattering dynamics particularly transparent. Building on the worldline
effective-field-theory framework of Goldberger and
Rothstein~\cite{goldbergerrothstein2006}, and more specifically generalising the
dynamical-renormalization-group resummation of Galley and
Rothstein~\cite{Galley:2016zee} and the variational principle for
non-conservative systems of Galley~\cite{Galley:2012hx}, De
Angelis~\cite{deangelis2026} formulates the weak-field dynamics and waveform
problem for generic relativistic orbits by integrating out the gravitational
field, with the trajectories treated exactly and the interactions treated
perturbatively. The resulting equations of motion do not require a prior map
between bound-orbit and scattering observables, while the waveform can be
reconstructed once the orbit is known. Bound and scattering motion then appear
as different regimes of a common classical evolution problem, not as two
unrelated perturbative constructions. For the present discussion, what matters
is methodological: PM information extracted from amplitudes can in principle be
embedded in a more general weak-field description of relativistic orbits.
Two further bridges between scattering and bound dynamics have appeared: a
relativistically covariant perturbative formalism for bound observables, in
which waveforms are integrals over rational functions closely related to
scattering-amplitude integrands, demonstrated so far in
electromagnetism~\cite{khalaf2026a2b}; and an extension of the
boundary-to-bound dictionary to waveforms, which also identifies the
limitations of applying it to waveforms truncated at finite order in
$G_N$~\cite{kalinporto2026waveforms}.

A useful contrast comes from the recent high-energy analysis of
Damgaard and Plant\'e~\cite{Damgaard:2026zqj}. Their study of the rescaled
high-energy expansion associated with the all-order impulse of Gruzinov and
Veneziano, originally derived in the massless case~\cite{Gruzinov:2014moa},
further analyzed at high energies by Rothstein and
Saavedra~\cite{Rothstein:2024nlq}, and reanalyzed by
Saavedra~\cite{saavedra2026}, finds that the resulting expansion, in the
specified rescaled variables, has zero radius of convergence, while the
unexpanded integral representation is finite on the positive real axis and the
perturbative series gives evidence for Borel
summability~\cite{Damgaard:2026zqj}. A useful comparison with other
asymptotic series in quantum field theory follows. The positive-coupling
$\lambda>0$ zero-dimensional $\phi^4$ model has an exact Bessel-function
representation of the inverse coupling $1/\lambda$ while its weak-coupling
expansion is divergent~\cite{Malbouisson:1999tz}; this illustrates again that
divergence of a perturbative expansion should not be conflated with
non-existence of an exact function, nor with non-Borel-summability. Classical
gravity therefore does not possess a universal answer to the question of
convergence. Some observables or subsectors have genuinely convergent PM
expansions, while other all-order reorganizations are asymptotic but resum to a
finite classical function. The distinction between ``exact resummation'' and
``convergent perturbation theory'' is therefore essential.

The high-energy result of Gruzinov and Veneziano~\cite{Gruzinov:2014moa} itself
is a particularly clean example of a kinematically correlated resummation. At
fixed rescaled couplings $\alpha_i=G_Ns/(m_i b)$, with $s=E^2$
and $E$ the total centre-of-mass energy, infinitely many powers of $G_N$
are reorganized into a finite integral representation for the
impulse~\cite{Gruzinov:2014moa,Rothstein:2024nlq,saavedra2026}. This is an
all-order result in the specified high-energy regime, but it should not be
interpreted as a proof of convergence of the ordinary PM series at fixed generic
kinematics, in particular because the radius of convergence of the PM series
depends on the relativistic factor $\gamma$ or energy of the binary. A
complementary nonperturbative construction is provided by Aoki and
Cristofoli~\cite{aokicristofoli2026}, who formulate nonperturbative five-point
amplitudes and apply them to gravitational waveforms for generic two-body
trajectories. This builds on the earlier all-order waveform programme of Adamo,
Cristofoli, Ilderton and Klisch~\cite{Adamo:2022qci}. This is conceptually
distinct from the high-energy impulse resummation: it reorganizes the radiative
amplitude itself rather than establishing convergence of the ordinary PM
expansion. A companion extension by Aoki, Cheng, Cristofoli, Huang and
Jeong~\cite{Aoki:2026wfm} applies KMOC to low-frequency waveforms from
black-hole mergers, using soft theorems to disentangle the Christodoulou
non-linear memory, logarithmic gravitational-drag contributions, and remnant
recoil beyond leading order.

% ---------------------------------------------------------------------
\subsection{The high-energy limit and Regge kinematics}\label{sec:regge}

The PM expansion is an expansion in $G_NM/b$ at fixed $\gamma$, and it is not
uniform as $\gamma\to\infty$. At high energy the effective expansion parameter
grows with the centre-of-mass energy, so that the limits $\gamma\to\infty$ and
$G_N\to0$ do not commute~\cite{buccioni2026mrk,alessio2025multiH}, and from 4PM
onwards the scattering angle itself develops logarithmic divergences at large
$\gamma$~\cite{dlapa2023rr,bini2023rr}. The appropriate framework here
is the Regge limit $s\gg|t|$, in which radiative corrections to the $2\to2$
amplitude iterate in the rapidity
$y\simeq\log(s/|t|)$~\cite{DelDuca:2022skz,alessio2025multiH}.

The iteration can be organized along the $t$-channel or along the $s$-channel.
In the $t$-channel one finds the graviton Regge trajectory and the gravitational
BFKL evolution, built from the Lipatov central emission
vertex~\cite{Lipatov:1982it,Lipatov:1982vv}. The trajectory is suppressed by
$t/s$, and the BFKL evolution arises only from unitarity cuts with two or more
soft gravitons, so both are quantum corrections~\cite{alessio2025multiH}. The
classical logarithms come from the $s$-channel. A single soft graviton exchanged
across an eikonal ladder gives the $H$-diagram of Amati, Ciafaloni and
Veneziano~\cite{Amati:1990xe}, which is obtained from the three-particle
unitarity cut in multi-Regge kinematics (MRK) and contributes an imaginary part
$\propto G_N^3s^3\log(s/|t|)$ at 3PM. This logarithm is universal: it does not
depend on the masses or spins of the colliding bodies~\cite{alessio2026regge}.
Iterating the construction gives a tower of multi-$H$ diagrams at $(2n+1)$PM
order whose leading Regge logarithm is $\log^n(s/|t|)$: $n=1$ is the $H$-diagram
at 3PM and $n=2$ the double-$H$ diagram at
5PM~\cite{alessio2025multiH,alessio2026regge}.

Three equivalent descriptions of this tower are available. The first is the
rapidity renormalization group of the forward-scattering effective field theory
of Rothstein and Saavedra~\cite{Rothstein:2024nlq}, in which the classical part
of the anomalous dimension is the gravitational BFKL kernel acting between pairs
of Glauber exchanges. The second is the iteration of three-particle cuts of
tree amplitudes in MRK. The third is a shock-wave formalism in which
gravitational Wilson lines evolve in rapidity under a boost
Hamiltonian~\cite{alessio2025multiH,alessio2026regge}. Because leading
logarithms are fixed by the soft sector they do not depend on the masses: the
massive and massless results coincide at leading logarithmic accuracy, as shown
explicitly for the $2\to2$ amplitude at 5PM and second self-force
order~\cite{alessio2026regge}.

MRK separates the longitudinal dynamics, which supplies the logarithms, from a
purely transverse problem in $d=D-2$ dimensions. For the real part of the 5PM
double-$H$ amplitude at leading logarithmic accuracy this reduces the four-loop
problem to massless two-point integrals in $d=2-2\epsilon$ transverse
dimensions. The most complicated of them is a kite integral with non-integer
exponents, expressed through a hypergeometric function ${}_3F_2$ at unit
argument, whose $\epsilon$-expansion involves only rational numbers and multiple
zeta values~\cite{alessio2025multiH}. The same factorization applies to the
radiative amplitude. The classical two-loop five-point amplitude for graviton
emission in MRK at leading logarithmic accuracy reduces to two-loop three-point
massless integrals in $d=2-2\epsilon$. Eleven master integrals are reduced to
five using the symmetry permutations under the group $\mathfrak S_3$ of the
external legs, and the result is expressed through single-valued polylogarithms
of weight at most two in one complex variable~\cite{buccioni2026mrk}. In none of
these leading-logarithm computations does an elliptic, K3 or Calabi--Yau
structure appear.

These logarithms are another instance of the distinction between integral
geometry and observable geometry. A KMOC argument shows that none of the
multi-$H$ diagrams contributes directly to classical observables, so the
leading logarithms cancel from the observables~\cite{alessio2025multiH}. They
nevertheless carry information, because analyticity and crossing relate them to
the conservative amplitude. Fixed-$t$ dispersion relations determine, under the
assumption of eikonal exponentiation, the single logarithm in the imaginary part
of the 5PM eikonal phase from the double logarithm in its real
part~\cite{alessio2025multiH}. Likewise, the leading-logarithm two-particle and
three-particle reducible contributions to the two-loop $2\to3$ amplitude give a
vanishing contribution to the waveform once KMOC is applied, so a
next-to-leading-logarithm treatment is needed and the massless--massive
universality is expected to fail for the waveform~\cite{buccioni2026mrk}.

Several points remain open. Leading logarithms at even PM orders, starting at
4PM, are not captured by the forward EFT or by the shock-wave formalism and
presumably have a different origin. The leading high-energy behaviour is,
however, captured at all PM orders, even and odd, by the resummation of
Saavedra~\cite{saavedra2026} discussed in Sec.~\ref{sec:pmresum}. It holds to
all orders in $G_N$ at fixed $G_Ns/(mb)$ and gives the leading impulse
explicitly through 11PM. The
gravitational Regge theory lacks the
$SL(2,\mathbb C)$ conformal symmetry of the transverse plane that underlies the
integrability of the QCD problem~\cite{alessio2026regge}. Evidence from
$\mathcal N=8$ supergravity indicates that eikonal exponentiation can fail at
subleading logarithmic accuracy for massless scattering from 4PM, which limits
what can be inferred beyond leading logarithms~\cite{alessio2025multiH}. The
impact of high-energy logarithms on gauge-invariant observables remains to be
clarified~\cite{alessio2026regge}.

% -------------------------------------------------------------
\subsection{Perturbiners and all-order classical fields}\label{sec:perturbiners}

The recursive construction of classical gravitational fields from
multiparticle currents is naturally understood in the language of
\emph{perturbiners}. A perturbiner is a classical solution of the
nonlinear field equations expanded in a formal multiparticle parameter;
its coefficients are Berends-Giele-type currents. This gives a
classical-field reading of tree-level scattering data and of the
recursive organization of nonlinear field equations~\cite{Rosly:1996vr,LipinskiJusinskas:2026ctz,sagex2}.

This terminology is useful for the all-order Schwarzschild
construction. Damgaard and Lee~\cite{damgaard2024} applied the
perturbiner approach directly to Einstein gravity with a point-particle
source and found a recursion which can be solved to all orders in $G_N$.
In harmonic/de Donder gauge the resulting series is geometric and
converges in its domain of analyticity to the known Schwarzschild metric.
Thus the perturbiner is the \emph{organization of the classical solution};
it should not be confused with a resummation prescription applied
afterwards to a divergent PM series.

\subsection{Cubic amplitude realization of the classical field}

The construction of Mougiakakos and
Vanhove~\cite{mougiakakos2024,geodesics2024} is closely related in
spirit, but it uses a different representation of the same recursive classical-field
logic. Einstein gravity is formulated in a cubic interaction
representation, introduced by Remmen and Cheung~\cite{remmencheung},
and coupled to an effective worldline action for a massive point
particle. The resulting off-shell graviton-emission current obeys a
recursive relation analogous to the currents appearing in the
perturbiner construction.

What distinguishes this formulation is that the recursion is
built directly from flat-space amplitude building blocks and off-shell
emission currents, so that nonlinear classical geometry emerges explicitly
from scattering-amplitude data.
It is not a second, independent notion of all-order resummation: the
all-order solution again reconstructs the Schwarzschild geometry, but
in an amplitude-based representation of the recursive classical field.
The same framework can then be used to derive geodesic observables
directly from the amplitudes.

% -------------------------------------------------------------
\subsubsection{The Schwarzschild metric from amplitudes}

Mougiakakos and Vanhove~\cite{mougiakakos2024} showed that the
recursive emission current has a closed-form solution reproducing the
Schwarzschild metric to all orders in $G_N$. The point is not merely
that the Schwarzschild solution can be derived once more: nonlinear
classical geometry can be reconstructed from flat-space
quantum-field-theory building blocks organized by a cubic interaction
representation.

The resulting metric may be written in a convenient coordinate system
as
\begin{equation}
 ds^2=A(r)dt^2-B(r)dr^2-r^2d\Omega_2^2,
\end{equation}
with the familiar Schwarzschild functions after the appropriate
coordinate choice. Intermediate amplitude calculations can generate
logarithmic terms or other coordinate-dependent structures. These
should not be interpreted as physical modifications of the
Schwarzschild geometry: they can reflect the gauge or coordinate
representation used in the off-shell reconstruction.

The Kerr metric has been treated in the same spirit by Sadu and
Vanhove~\cite{Sadu:2026wnn}. They give in closed form the transformation from
Boyer--Lindquist to the canonical harmonic coordinates selected by the
multipolar post-Minkowskian prescription, to all orders in $G_N$ and in the
spin. The proof rests on a classification of the residual harmonic freedom of a
stationary spinning source, which leaves a decaying homogeneous solution only in
the spatial components at 3PM order. This mode is a pure gauge mode, equivalent
to a multipolar post-Minkowskian gauge moment, and the exact chart selects the representative in which
it vanishes. The post-Minkowskian coefficients are given in closed form through
fifth order, with an arctangent first appearing at fourth
order~\cite{Sadu:2026wnn}.

% -------------------------------------------------------------
\subsubsection{Geodesics from flat-space amplitudes}\label{sec:geodesics}

The same cubic formalism can be applied to the motion of a light body
in the field of the heavy source. The leading self-force sector is then
the geodesic problem in the exact Schwarzschild background.
Mougiakakos and Vanhove~\cite{geodesics2024} derived this dynamics
directly from flat-space amplitudes using the cubic formulation and the
effective worldline action.

This complements PM scattering. The PM expansion
organizes the two-body interaction order by order in $G_N$, whereas the
leading self-force limit resums the heavy-source field and treats the
light body perturbatively. The two descriptions overlap and can be used
to constrain each other. In particular, the cubic self-force
construction gives an explicit mechanism by which weak-field amplitude
data can be reorganized into an all-order-in-$G_N$ classical
background. The distinction between the ``PM regime'' and the
``self-force regime'' is therefore one of organization of the
information, rather than necessarily a distinction between different
underlying classical observables.

The perturbiner viewpoint also explains why amplitude and bound regimes fit
into the same classical construction. The underlying object is the
nonlinear field and its worldline dynamics. Scattering amplitudes are extracted
from asymptotic data, while bound orbits can be described within the
corresponding classical dynamical system under different boundary conditions.
This should be understood as a classical-dynamics statement rather than as a
theorem identifying all bound and scattering observables. This is complementary
to the generic-orbit formulation of De Angelis~\cite{deangelis2026}, where the
equations of motion are obtained without first imposing a scattering-to-bound
dictionary.

The comparison between the PM and PN expansions is highly non-trivial at
advanced orders. A relativistic scattering calculation naturally packages
conservative and radiative information in a common framework, whereas the
extraction of a conservative observable requires a careful region analysis.
Conversely, PN theory separates near-zone conservative dynamics from
radiation, but tail effects feed radiative information back into conservative
observables at sufficiently high PN order. Matching PM and PN results beyond
the lowest orders therefore requires a consistent treatment of radiation,
tails and iterations~\cite{dlapa2021,Dlapa:2024cje,Dlapa:2025biy,Dlapa:2026oyq,Driesse:2026qiz,Brunello:2026rdk}.

% -------------------------------------------------------------
\subsection{Conservative and radiative regions}\label{sec:cons-rad}

At sufficiently high PM order, the separation between conservative and radiative
dynamics becomes subtle. The potential region by itself does not necessarily
define a physical conservative observable.  The interplay becomes explicit
at the fifth PM and second self-force order where radiative regions and
matching terms are required to cancel infrared poles and apparent kinematic
singularities that arise in intermediate potential-region
expressions~\cite{Bern:2021yeh,BBPV_review}. The physical observable is
obtained only after the relevant regions and iterations have been combined. 

The complexity of this conservative-radiative interplay escalates significantly
at higher orders, becoming starkly explicit at 5PM and second self-force
order~\cite{Driesse:2026qiz}. At this four-loop order, the potential-region
contribution develops a velocity singularity at $\gamma= 3$ originating from a
Landau singularity of the K3 maximal cut. The K3 period develops a node at that
kinematic point, which lies on the integration contour, and removing the
divergence without introducing new infinities fixes the memory contribution up
to a single constant~\cite{Schwartz:2026wtm}. The singularity is cancelled by
conservative memory contributions associated with the radiative region, while
the corresponding dimensional-regularization pole cancels against the radiative
tail contribution. The analysis further shows that the standard use of Feynman
propagators does not automatically implement these cancellations, motivating a
modified prescription for extracting the conservative sector. The far-zone PN
analysis of Brunello~\cite{Brunello:2026six} derives the 4PM, 5PM and 6PM
conservative scattering angles in both the local and the $\gamma-3$
prescriptions, providing an independent check of their consistency from the EFT
side. In the worldline formulation the question is settled at the level of the
propagator prescription: causal, retarded propagators implement the in-in
boundary conditions directly, so that radiation-reaction effects are produced by
the formalism rather than reconstructed after the fact~\cite{Jakobsen:2022psy}.

This is an important qualification for the geometric programme: the geometry of
an individual integral or momentum region need not be the geometry of the final
observable. The physical quantity emerges only after regions, iterations,
infrared subtractions and matching contributions have been combined. Geometry
identifies the analytic building blocks, not their physical linear combination.

A complete classical calculation must distinguish conservative potential-region
contributions from radiative effects. The method of regions provides a useful
language. In the potential region, loop energies are parametrically smaller than
spatial momenta and the integrals resemble instantaneous interactions. Radiation
regions retain on-shell propagation and are responsible for dissipative effects
and for the matching required to obtain the physical observable.

% -------------------------------------------------------------
\subsection{Why scattering is useful}

The two-body bound-state problem contains a large amount of information, but its perturbative organization can be cumbersome. Scattering is simpler because the asymptotic states are well defined. The key observables are the impulse,
\begin{equation}
 \Delta p_i^\mu=p_{i,\mathrm{out}}^\mu-p_{i,\mathrm{in}}^\mu,
\end{equation}
and, for conservative dynamics, the scattering angle $\chi$, which
represents the deflection between the asymptotic incoming and outgoing
trajectories.

The advantage is that amplitudes carry the same gauge-invariant
information that controls the scattering angle. One may reconstruct a
Hamiltonian, an EOB metric, or a set of gauge-invariant observables without
committing to a unique off-shell potential~\cite{kosower}.

% -------------------------------------------------------------
\subsection{Radial action and exact classical resummation}\label{sec:radialaction}

 At fixed energy $E$ and angular momentum $J$, the conservative scattering angle
can be obtained from the radial action (with the appropriate asymptotic
subtraction)
\begin{equation}
I_r(E,J)=2 \int_{r_{\min}}^\infty dr\,p_r(E,J,r),
  \end{equation}
  where $p_r(E,J,r)$ is the radial momentum, by differentiation
  \begin{equation}
 \chi(E,J)=-\pi-\frac{\partial I_r(E,J)}{\partial J}\,.
\end{equation}
It suits the question of exact resummation well: it is an on-shell quantity,
and the conservative scattering angle follows from it by differentiation.

In integrable conservative dynamics the same Hamilton-Jacobi object also
controls bound motion after analytic continuation of the orbital
parameters~\cite{Bini:2026uqw}. It is therefore more fundamental for this
purpose than a particular off-shell potential or coordinate representation.

A recent explicit example is the all-order analysis of the radial action for
massive geodesics in Schwarzschild and related spherically symmetric
backgrounds. Bini and Di Russo~\cite{Bini:2026uqw} show that the radial action
admits closed resummations in terms of hypergeometric and Fox-Wright functions
in the eikonal limit, and consequently that the scattering angle can be resummed
as well. In four-dimensional Schwarzschild, the construction is also related to
the quantum Seiberg-Witten/MST ``renormalized angular momentum'', giving an
independent period-like representation of the same classical observable.

In the Schwarzschild probe problem the starting point
is an exact classical geometry and an exact geodesic integral; the
resummed radial action is therefore an exact observable of that
geometry. In the high-energy two-body problem the resummation is
instead a statement about a special kinematic sector of the
perturbative scattering problem.
These are two aspects of the same phenomenon.  The Schwarzschild
metric resums the analytic PM expansion in $G_NM/r$ in the probe regime where
$\nu\to0$, whereas the high-energy result resums the couplings
$\alpha_i=G_Ns/(m_i b)$ at fixed $\alpha_i$ in the regime
$m_i^2/s\ll1$, and applies beyond the probe limit.

There is a further conceptual point. The PM expansion of the scattering angle is
not necessarily the final object of interest. Whenever the underlying classical
dynamics can be solved or represented non-perturbatively, the infinite sequence
of PM coefficients can be viewed as local information about an exact observable.
In the test-mass limit, for example, the Schwarzschild geodesic problem provides
such a completion: the exact deflection angle is obtained from the radial
geodesic integral, and the PM series is its expansion at weak field. The
existence of this exact representation makes clear why a classical PM series
need not have the same status as an asymptotic quantum perturbation series. When
a Taylor expansion exists, its radius of convergence is controlled by
singularities of the classical observable (for instance the critical-orbit
structure), rather than by a generic factorial growth of Feynman diagrams.

% -------------------------------------------------------------
\subsection{Probe scattering and labeled-tree organization}
\label{sec:cayley}

Bautista, De Angelis, Kosower, O'Connell and Sergola~\cite{bautista2026hidden}
have shown that, in the probe limit, scattering amplitudes in theories without
self-interactions of the massless messenger --- a family of scalar theories,
electrodynamics, and half-BPS black holes in $\mathcal N=8$ supergravity ---
admit an all-order organization in labeled (Cayley) trees.
The classical multi-emission amplitudes are recursively determined by a factorization
theorem, while their combinatorial structure is encoded by the $N^{N-2}$
Cayley trees on $N$ vertices. The Feynman $i\varepsilon$ prescription selects
the worldline Green function $\max(t_i,t_j)$ in Schwinger time.
Taking the logarithm of the probe amplitude gives an eikonal-like phase
whose classical part is a Mayer expansion over tree graphs. This phase
is the on-shell action, up to boundary terms, and its derivatives determine
the scattering angle and, after analytic continuation, bound-orbit
observables~\cite{boulwarebrown1968,kalinporto2020a,kalinporto2020b}.

This construction complements the perturbiner and cubic-amplitude approaches
of Secs.~\ref{sec:perturbiners} and~\ref{sec:geodesics}. There the all-order
input is the nonlinear field of the heavy source, whereas here the field is
linear and the all-order structure resides in the probe trajectory. In the
gravitational two-body problem both nonlinearities are present. Although the
underlying factorization theorem also applies in gravity, extending the
Cayley-tree organization to include graviton self-interactions remains an
open problem~\cite{bautista2026hidden}.

% -------------------------------------------------------------
\section{Classical gravity from scattering amplitudes}\label{sec:ampobs}
% -------------------------------------------------------------

We explain how to extract the relativistic PM expansion for a classical
observable by taking an appropriate limit of a quantum scattering amplitude.

% -------------------------------------------------------------
\subsection{The classical limit of scattering amplitudes}\label{sec:classlimit}

Two complementary heavy-mass effective descriptions make the simplicity of the
classical limit manifest at the level of the amplitude itself: the Heavy Black
Hole Effective Theory of Damgaard, Haddad and
Helset~\cite{damgaardhaddadhelset2019}, and the heavy-mass effective field
theory (HEFT) of Brandhuber et al.~\cite{Brandhuber:2021kpo,Brandhuber:2021bsf},
both of which organize
the amplitude directly in powers of the momentum transfer over the mass and
avoid the need to subtract iterated, non-classical pieces order by order.

The classical limit is a correlated semiclassical limit rather than the formal
operation of setting $\hbar$ to zero. The macroscopic kinematics of the
trajectories are held fixed while the momentum transfer is scaled to the soft
region. The standard scattering-amplitude treatment of this limit and its
relation to classical observables is reviewed in the SAGEX
literature~\cite{sagex2,Bjerrum-Bohr:2022blt}.

For two massive particles separated by a macroscopic impact parameter $b$, the
momentum transfer is of order the inverse impact parameter. Restoring $\hbar$,
it is therefore convenient to introduce a classical momentum-transfer variable
$\bar q$ through
\begin{equation}
q^\mu=\hbar\,\bar q^\mu ,
\end{equation}
while keeping the incoming momenta and masses of order $\hbar^0$. The impact
parameter is then conjugate to $\bar q$ rather than to $q$ itself. The limit
$\hbar\to0$ is consequently a semiclassical limit at fixed macroscopic
kinematics.

The 1PM dynamics are determined entirely by tree-level graviton
exchange~\cite{Bjerrum-Bohr:2022blt,sagex2}. Restoring explicit powers
of $\hbar$ makes the classical scaling manifest, although the precise
power depends on the normalization of states, the $S$-matrix and the
phase-space measure. We therefore display only the invariant scaling,
\begin{equation}
    \mathcal{M}^{(1)}
    \propto
    G_N\,\frac{\mathcal{N}^{(1)}(\gamma)}{\bar q^2},
\end{equation}
where $\mathcal{N}^{(1)}$ is a kinematic numerator dependent on the
relative Lorentz factor
\begin{equation}\label{e:gamma-def}
\gamma=\frac{p_1\cdot p_2}{m_1m_2}
       =\frac{1}{\sqrt{1-v^2}}.
\end{equation}
For scalar point-particle probes, this numerator takes the form
\begin{equation}
    \mathcal{N}^{(1)}(\gamma)
    =m_1^2m_2^2(2\gamma^2-1).
\end{equation}
This directly yields the 1PM eikonal phase (or an equivalent
1PM potential) once the normalization convention is fixed.

At one loop, corresponding to 2PM, the amplitude contains both genuinely new
classical information and iterations of the 1PM
interaction~\cite{Bjerrum-Bohr:2013bxa}. The separation is most cleanly
formulated at the level of the scattering operator, namely by using the
exponential representation introduced in~\cite{Damgaard:2021ipf} and
applied to classical observables in~\cite{Damgaard:2023ttc}:
\begin{equation}
 \hat S=\exp\!\left(\frac{i}{\hbar}\hat N\right),
 \qquad
 \hat N=\hat T-\frac{i}{2\hbar}\hat T^2+\cdots,
\end{equation}
where operator products include the appropriate intermediate-state integrations.
The quadratic term subtracts the contribution corresponding to the iterated
lower-order interaction generated by exponentiating the leading scattering
operator. The remaining part of the one-loop contribution contains the new 2PM
classical information.

Organising the evaluation of the classical observable in the KMOC
formalism~\cite{kosower} using the $\hat N$ operator leads to expressions that
are explicitly finite in the $\hbar\to0$ limit with an explicit cancelation of
the spurious $1/\hbar$ contributions~\cite{Damgaard:2023vnx}. The precise powers of $\hbar$ assigned to
intermediate amplitudes depend on the normalization of states and phase-space
measures. What is invariant is the separation between genuinely new classical
information and iterations of lower-order classical interactions. The
exponential representation provides that separation without assigning physical
significance to convention-dependent intermediate powers of $\hbar$.

% --- description of the gravitational eikonal ---
A complementary but distinct organization is provided by the
gravitational eikonal approach~\cite{Amati:1990xe,DiVecchia:2023frv}.
The elastic $2\to2$ amplitude is Fourier transformed to
impact-parameter space, where the corresponding $S$-matrix is
organized as
\begin{equation}
  1+i\widetilde{\mathcal M}(b)
  =\bigl(1+2i\Delta(b)\bigr)e^{2i\delta(b)},
  \qquad
  \delta=G_N\delta^{(1)}+G_N^2\delta^{(2)}+\cdots .
\end{equation}
Here $\delta$ contains the classically enhanced contributions,
while $\Delta$ parametrizes the terms not included in the
exponent, which constitute the quantum remainder in the usual
classical organization. Thus, the full impact-parameter-space
$S$-matrix is not simply a pure phase.

Classical observables are extracted by Fourier transforming back
to momentum space and evaluating the resulting integral by
stationary phase. The saddle-point equations relate the eikonal
impact parameter $b$ to the impact parameter
$b_J=J/p$, which is orthogonal to the incoming spatial momenta:
\begin{equation}
 b_J=b\cos\frac{\Theta}{2},
 \qquad
 2p\sin\frac{\Theta}{2}
 =-\hbar\frac{\partial}{\partial b}
       \operatorname{Re}(2\delta(s,b)).
\end{equation}
In particular, $b$ and $b_J$ differ beyond leading order, and
this distinction affects the higher-PM deflection angle
\cite{DiVecchia:2023frv}.

At 3PM, the eikonal phase develops an imaginary part associated
with inelastic three-particle channels and graviton emission.
The framework has also been extended by promoting the eikonal
to an operator acting on graviton states, thereby incorporating
radiation and its back-reaction. Radiative observables have been
computed through 3PM, with linear radiation-reaction effects
also obtained at 4PM~\cite{DiVecchia:2022piu}. At 2PM, the
quadratic term generated by exponentiating $\delta^{(1)}$ is
an iteration, whereas $\delta^{(2)}$ contains the genuinely
new contribution.

After the iteration has been removed, the classical 2PM contribution can be
evaluated in the relevant triangle and box regions. Its resulting impulse and
scattering angle reproduce the known relativistic dynamics and agree with
Schwarzschild geodesic scattering in the test-mass limit. This provides an
important physical check on the classical extraction
procedure~\cite{Damgaard:2023ttc}.

The same principle underlies the KMOC construction of classical
observables~\cite{kosower,Aoki:2026wfm}. By setting up widely separated, localized
wavepackets for the initial massive bodies and propagating them from the
infinite past to the infinite future, one can extract classical observables
directly from the $S$-matrix without needing to construct an intermediate
Hamiltonian. In the classical limit, where momentum transfer scales as $q^\mu =
\hbar \bar{q}^\mu$, the integration over the wavepacket resolves into a
convolution over the on-shell momentum transfer, directly linking the classical
impulse or scattering angle to the loop-level amplitudes. Here too, what
matters is the identification of genuinely new classical
information, isolated from iterations and convention-dependent assignments of
$\hbar$.

% -------------------------------------------------------------
\subsection{\texorpdfstring{The $\hat N$ operator, the eikonal and the Magnus expansion}{The N operator, the eikonal and the Magnus expansion}}
\label{sec:Noperator}

The operator $\hat N$ is defined by $\hat S=\exp(i\hat N/\hbar)$, as a property
of the $S$-matrix itself~\cite{Damgaard:2021ipf,Damgaard:2023ttc}.
Unitarity of $\hat S$ makes $\hat N$ Hermitian, choosing the branch of the
logarithm continuously connected to $\hat S=1$. With the convention $\hat
S=1+i\hat T/\hbar$, expanding the logarithm gives
\begin{equation}
\hat N=\hat T-\frac{i}{2\hbar}\hat T^2
-\frac{1}{3\hbar^2}\hat T^3+\cdots,
\end{equation}
expressing its matrix elements through on-shell amplitudes and unitarity sums
over intermediate states. Its definition requires neither a choice of
interaction Hamiltonian nor a time-ordered representation of $\hat S$. The
matrix elements of $\hat N$ can be computed using the same relativistic
amplitude methods as those of $\hat T$. The operator logarithm reorganizes the
amplitude so that superclassical iterations of lower-order interactions are
subtracted at the operator level; when observables are constructed from $\hat
N$, the remaining iterations are generated systematically by its action on the
relevant observables~\cite{Damgaard:2023ttc,Damgaard:2023vnx}.

% --- revised Nov. 2026: N operator versus the eikonal ---

The operator $\hat N$ should not be identified with the
gravitational eikonal. As discussed in Sec.~\ref{sec:classlimit},
the eikonal is extracted from the impact-parameter representation
of the elastic amplitude by separating the classically enhanced
contributions exponentiated into $\delta$ from the remainder
encoded in the prefactor $\Delta$. The subsequent saddle-point
evaluation of the Fourier transform back to momentum space
provides the classical scattering observables. This construction
is therefore not adequately characterized as simply taking the
logarithm of an elastic matrix element.

By contrast, $\hat N$ is defined directly by the full scattering
operator. In particular,
\begin{equation}
\langle p'|\log\hat S|p\rangle
\neq \log\langle p'|\hat S|p\rangle,
\end{equation}
because the operator products entering $\log\hat S$ involve sums
over intermediate states, including inelastic channels such as
gravitational radiation. In the classical two-body comparison,
the two constructions give the same contributions through 2PM,
but this agreement does not extend to 3PM
onwards~\cite{Damgaard:2021ipf,Damgaard:2023ttc}.
The two constructions should thus be regarded as distinct
organizations of scattering data, rather than as different
representations of a single object.

Nor is $\hat N$ a Magnus expansion. Writing a unitary operator as the
exponential of a Hermitian generator is a general property of unitary evolution,
while the composition of exponentials is governed by the
Baker--Campbell--Hausdorff formula. Neither construction requires the Magnus
expansion. What Magnus provided~\cite{magnus1954} is a specific series for the
logarithm of a time-ordered exponential, the solution of a linear differential
equation $\dot Y=A(t)\,Y$~\cite{Blanes}. When $\hat S$ is represented by the
Dyson series of the interaction Hamiltonian, the Magnus expansion provides one
way of computing $\hat N$ perturbatively. This approach has been developed for
relativistic quantum field theory in~\cite{Brandhuber:2025igz}. It is a
computational representation, not the definition of $\hat N$, which is fixed
directly by the $S$-matrix. In what follows, ``Magnus expansion'' and ``Murua
coefficients'' refer to this computational construction. The matrix elements of
$\hat N$ are often called Magnus amplitudes, while its vacuum matrix element in
the worldline formalism is called the Magnusian~\cite{Kim:2025gis}.

Four related quantities should be distinguished: the classical scattering
generator extracted from $\hat N$, the vacuum matrix element of $\hat N$ (the
Magnusian), the classical eikonal phase and the radial action. For the
definition of the classical eikonal phase used in the worldline formulation, it
coincides with the on-shell action, up to boundary terms and
convention-dependent normalizations. The scattering generator is generally a
different object. Kim et al.~\cite{Kim:2025gis} derive an exact relation between
these quantities and show that, in integrable conservative scattering, the
scattering generator and the eikonal phase are related by a Legendre
transformation. This simple correspondence need not survive when spin or
radiation is included. The analysis of~\cite{Kim:2025gis} further conjectures a
relation between the classical limit of $\hat N$ and the in-in effective action.
Since these are a priori distinct objects, this identification should be
regarded as a conjecture rather than an established equivalence.

% -------------------------------------------------------------
\subsection{Magnus expansion and worldline applications}
\label{sec:magnusworldline}

At higher orders, the logarithm of the $S$-matrix organizes the
subtraction of iterated contributions. When computed through the
Magnus expansion, its perturbative coefficients can be expressed
in terms of nested commutators and rooted trees. Murua
coefficients~\cite{murua2006} provide the corresponding
combinatorial weights, allowing the genuinely new coefficients
of $\hat N$ to be extracted efficiently (see~\cite{Kim:2026wyv}
for a recent generalized-unitarity approach).
See~\cite{Bautista:2026fcp,Brunello:2026rdk,Bjerrum-Bohr:2026eff} for
applications to black-hole perturbation theory and phase shifts extracted from
amplitudes, and~\cite{Brandhuber:2025igz} for the general systematics and their
simplifications in classical-observable computations.

In worldline computations of gravitational-wave scattering off black holes, the
$N$-matrix element is assembled from the \emph{Murua value} of each Feynman
integral~\cite{Bautista:2026fcp}. An integral with $n$ propagators that can go
on shell, $k$ of which carry the advanced rather than the retarded prescription,
enters with weight $k!\,(n-k)!/(n+1)!$. Summed over the $2^n$ choices, this
defines a weighted average over causal prescriptions, whereas the amplitude
itself uses the retarded prescription throughout. This rule has since been
derived in general~\cite{brandhuber2026magnus,Kim:2026wyv}. The construction now
extends to spinning black holes at $O(G_N^5)$~\cite{bautista2026kerrG5}. The
partial-wave projection of the $N$-matrix element is matched to the phase shift
and absorption factor of black-hole perturbation theory, after a rotation from
the frame adapted to the incoming wave to the frame adapted to the spin. The
$N$-matrix element thus provides an infrared-finite encoding of the scattering
data in the presence of spin. Loop-level absorptive effects will, however,
require revisiting the construction: the in-in formalism imposes a definite
causal flow through the time-asymmetric vertices that describe absorption, in
tension with the average over prescriptions that defines the Murua
values~\cite{bautista2026kerrG5}.

The vacuum matrix element $N=\langle0|\hat N|0\rangle$ has recently been
computed at 4PM, including linear-in-spin effects, in the worldline quantum
field theory (WQFT) formalism ~\cite{gonzo2026softwqft}. For aligned spins,
$-\partial N/\partial L$ reproduces the full scattering angle through 3PM, but
not at 4PM, where radiation-induced recoil in the centre-of-mass frame separates
the two. Moreover, even at 3PM, where the angles agree, $N$ differs from the
radial action because of radiation-reaction effects. The full 4PM Magnusian
develops a soft divergence proportional to the 3PM radiated energy, with Coulomb
and tail contributions. In the region analysis, the tail pole comes from the
radiation--radiation region and the Coulomb pole from the mixed
potential--radiation region. These divergences cancel from the momentum impulse
and spin kick, while reproducing the infrared divergence of the one-loop
waveform~\cite{gonzo2026softwqft}. Using a Feynman $i0^+$ prescription, one
obtains an infrared-finite conservative Magnusian which, for aligned spins,
equals the radial action at 4PM. 
The function space appearing in the 4PM impulse involves
multiple polylogarithms and iterated integrals over squares
and products of complete elliptic integrals, including the
K3 sector discussed in Sec.~\ref{sec:4pm}.

The probe-limit analysis of Sec.~\ref{sec:cayley} makes the role of the Feynman
prescription particularly explicit ~\cite{bautista2026hidden}. In that
construction, the phase extracted from the logarithm of the coordinate-space
amplitude is an on-shell action, organized by unrooted trees with the worldline
kernel $\max(t_i,t_j)$ selected by the Feynman prescription. By contrast, the
Magnus expansion organizes $\log\hat S$ in rooted trees weighted by Murua
coefficients. One might hope to relate these constructions through a different
choice of boundary conditions for the trajectory. However, among the worldline
Green's functions allowed by the equation of motion, $\max(t_i,t_j)$ plus
homogeneous terms, the authors find none that reproduces the Magnus expansion
beyond four emissions, even for half-BPS black holes in $\mathcal N=8$
supergravity, whose probe orbits are integrable~\cite{bautista2026hidden}. This
does not exclude other possible relations between the two constructions, but
shows that their difference cannot be accounted for simply by changing the
boundary conditions within the class considered. It also underlines that
statements about the coincidence of the scattering generator and an on-shell
action depend on the precise definition of the eikonal phase, of which several
inequivalent ones are in use~\cite{bautista2026hidden}.

% -------------------------------------------------------------
\section{The effective-one-body (EOB) description}
% -------------------------------------------------------------

The effective-one-body (EOB) framework~\cite{eob} maps the two-body problem
onto an effective particle moving in an effective metric. In isotropic
coordinates, this metric may be written as
\begin{equation}
 ds_{\rm eff}^2=A_{\rm eff}(r)dt^2
 -B_{\rm eff}(r)\bigl(dr^2+r^2d\Omega_2^2\bigr),
\end{equation}
with additional energy- and mass-ratio-dependent information encoded in the effective Hamiltonian.

In the center-of-mass frame one may write a relativistic PM Hamiltonian in the form
\begin{equation}
 H=\sqrt{\mathbf p^2+m_1^2}+\sqrt{\mathbf p^2+m_2^2}+V_{\rm PM}(\mathbf p,\mathbf r),
\end{equation}
where
\begin{equation}
 V_{\rm PM}=\sum_{n\geq1}G_N^n V_n.
\end{equation}
The relation between an amplitude and a potential is not unique because
canonical transformations can modify the potential while leaving observables
unchanged. For this reason the scattering angle or radial action is often a
better invariant target than a particular potential representation.

At 1PM, one-graviton exchange reproduces the relativistic generalization of
Newtonian scattering. In a convenient normalization the velocity dependence is
controlled by $2\gamma^2-1$. At higher orders, loop amplitudes produce both new
conservative information and iteration terms. The latter are removed by the
exponential formalism or by an equivalent matching procedure. 

The amplitude programme and EOB are naturally connected through the
scattering angle. If the PM Hamiltonian is known, one computes
$\chi(E,J)$. Conversely, one can determine EOB potentials by demanding
that the EOB dynamics reproduce the same scattering angle order by
order~\cite{Damgaard:2021rnk,Bjerrum-Bohr:2022blt}.

The phrase ``order by order'' should not be interpreted as implying
that the final observable is intrinsically perturbative. The EOB
construction can be viewed as a resummation framework: a finite amount
of PM information is encoded into an effective metric or Hamiltonian
whose dynamics contains infinitely many powers of $G_N$. In the
test-mass limit this becomes explicit, since the Schwarzschild metric
itself provides the resummed background and the exact scattering angle
is obtained from its geodesics. The same logic motivates using
self-force and EOB information to organize finite-mass-ratio PM data.

For this matching it is useful to introduce a squared-momentum potential
$U(r,E)$, defined by
\begin{equation}
 \mathbf p^2=p_\infty^2-U(r,E),
\end{equation}
where $p_\infty$ is the asymptotic centre-of-mass momentum. This potential
is distinct from the interaction energy $V_{\rm PM}$ in the Hamiltonian
above. With the impact-parameter-preserving map
$J/p_\infty=J_{\rm eff}/p_{\rm eff}$, where $p_{\rm eff}$ is the
asymptotic effective momentum and $J_{\rm eff}$ the effective angular
momentum, matching the radial scattering integrands
gives~\cite{Damgaard:2021rnk}
\begin{equation}
 1-\frac{U(r,E)}{p_\infty^2}
 =\frac{B_{\rm eff}(r)}{\gamma^2-1}
 \left(\frac{\gamma^2}{A_{\rm eff}(r)}-1\right).
\end{equation}
The matching is fixed by the gauge-invariant scattering angle.

The EOB framework is particularly valuable for waveform modelling because it
provides a resummation of the perturbative information and connects naturally to
the strong-field regime. The PM calculation supplies analytic boundary data at
weak coupling, while numerical relativity and self-force calculations constrain
the complementary regions of parameter space.

The PM programme has reached four-loop, 5PM calculations in several sectors: the
conservative dynamics at first~\cite{Driesse:2024xad,Dlapa:2025biy} and
second~\cite{Driesse:2026qiz} self-force order, and the complete 5PM dynamics at
first self-force order, including the radiated energy and
recoil~\cite{Driesse:2024feo}. For the rest of this review, the relevant fact is
that diagrammatic complexity grows without a matching growth in the number of
genuinely new period geometries.

% -------------------------------------------------------------
\section{The geometry of Feynman integrals}\label{sec:geometry}
% -------------------------------------------------------------

We describe how to identify the algebraic geometry underlying a Feynman
integral and derive the differential equations it satisfies, that is, the
geometry of which the integral is a period. We begin with a minimal dictionary
and a first example that already displays the full geometric hierarchy.

% -------------------------------------------------------------
\subsection{Orientation: a minimal dictionary and a first example}
\label{sec:orientation}

Two languages appear throughout: that of multiloop integration and that of
algebraic geometry. We collect here the minimum vocabulary from each; the
non-trivial statements are precisely those in which the two interact.

\paragraph{Integrals.}
An \emph{integral family} is the set of integrals obtained from a fixed
list of propagators by letting their integer powers vary, negative
powers representing numerators. A \emph{sector} is the subset of a
family in which a prescribed subset of the propagators is present, and
the \emph{corner integral} of a sector is the member with each of those
propagators raised to the first power and no numerator. Integration-by-parts
(IBP) identities express every member of a family in terms of a finite
basis of \emph{master integrals}; the number of masters in a sector is
the dimension of the associated cohomology, and is typically far smaller
than the number of integrals belonging to it. The \emph{maximal cut} of
a sector replaces its propagators by delta functions, that is, takes
residues around them. The resulting \emph{leading singularity} solves
the homogeneous part of the differential equation obeyed by the sector,
which is what makes it a diagnostic: it can be computed without
evaluating the integral. A rational or algebraic leading singularity is
compatible with polylogarithmic behavior, but does not by itself establish
it for the full sector; the other masters and the subsectors must also be
considered. A non-trivial residual period integral can instead reveal
elliptic or higher-dimensional geometry.

\paragraph{Geometry.}
A \emph{period} is the integral of an algebraic differential form over a
cycle of an algebraic variety; the classical examples are
$\int dx/\sqrt{x(1-x)(1-zx)}$ on an elliptic curve and $2\pi i$ on
$\mathbb C^\times$. Feynman integrals are \emph{relative} periods,
because the domain of integration is a simplex bounded by the coordinate
hyperplanes $x_e=0$ rather than a closed cycle, so that the appropriate
cohomology is taken relative to that boundary. When the variety depends
on a parameter $z$ --- for PM integrals, on the single kinematic variable
-- its periods vary holomorphically in $z$ and satisfy a linear ordinary
differential equation, the \emph{Picard--Fuchs} equation. The order of
that equation is the rank of the relevant cohomology: two for an
elliptic curve, three for the K3 families encountered below, four for a
Calabi--Yau threefold. Its singular points are the values of $z$ at
which the variety degenerates, and \emph{monodromy} is the linear
transformation undergone by a basis of periods when $z$ is transported
around such a point. Monodromy is the invariant that recognizes two
differently presented operators as describing the same period problem,
which is why it appears in the geometric fingerprint of
Sec.~\ref{sec:catalogue}. In dimensional regularization the exponents in
the parametric integrand are not integers; the relevant object is then a
\emph{twisted} period, computed with a connection
$d+\epsilon\,d\log P\wedge$ in place of $d$, as discussed in
Sec.~\ref{sec:picardfuchs}.

\paragraph{The hierarchy in one family of graphs.}
How the geometry grows with the loop order can be read off from the
simplest graphs that display it, the \emph{sunset} integrals: two
vertices joined by $L+1$ massive propagators at $L$ loops. Their
Symanzik polynomials are
\begin{equation}
\mathcal U=\Big(\prod_{e=1}^{L+1}x_e\Big)\sum_{e=1}^{L+1}\frac{1}{x_e},
\qquad
\mathcal F=\mathcal U\sum_{e=1}^{L+1}m_e^2x_e-p^2\prod_{e=1}^{L+1}x_e,
\end{equation}
so that $\mathcal F$ has degree $L+1$ in the $L+1$ projective variables
$x_e$. The hypersurface $\{\mathcal F=0\}\subset\mathbb P^{L}$ is
therefore anticanonical, hence Calabi--Yau, of dimension
$L-1$~\cite{bloch,Lairez:2022zkj,Bonisch:2021yfw}. Raising the loop order
by one raises the dimension of the geometry by one, as in
Table~\ref{tab:sunset}.

\begin{table}[h]
\centering
\begin{tabular}{lllll}
\toprule
Loops $L$ & Edges & $\{\mathcal F=0\}$ & PF order & Function type\\
\midrule
$1$ & $2$ & two points in $\mathbb P^1$ & $1$ & logarithms\\
$2$ & $3$ & elliptic curve & $2$ & elliptic integrals\\
$3$ & $4$ & K3 surface & $6$ & K3 periods\\
$4$ & $5$ & Calabi--Yau threefold & $12$ & CY$_3$ periods\\
\bottomrule
\end{tabular}
\caption{The sunset integrals at low loop order; $L=1$ is the bubble and
$L=2$ the sunset. The graph polynomial $\mathcal F$ cuts out a
Calabi--Yau variety of dimension $L-1$ in $\mathbb P^L$. The PF orders
refer to the homogeneous period equations for generic masses in two
dimensions; in the equal-mass specialization they reduce to $L$.
The last column indicates the characteristic function type of the
corresponding integrals. For the sunset
see~\cite{bloch,Bloch:2014qca,Lairez:2022zkj}; the four-loop equal-mass case was
brought to $\epsilon$-factorised form in~\cite{Poegel:2022ttr}.}
\label{tab:sunset}
\end{table}

Two features of this table matter for what follows. The first is that
the entries are genuinely different geometries rather than successive
complications of the same one: the bubble is polylogarithmic because its
variety is a punctured Riemann sphere, and no change of variables turns
a K3 period into an elliptic one. The second is the pattern of loop
orders. The 4PM and 5PM sectors catalogued in
Sec.~\ref{sec:catalogue} realize the same two entries, a K3 surface at
three loops and a Calabi--Yau threefold at four loops, even though the
varieties and their Picard--Fuchs operators are not those of the sunset
family. The gravitational problem is much richer in graph topologies
than the sunset family, and yet arrives at the same short list of period
geometries; this is the compression principle of this review in its
simplest form.

% -------------------------------------------------------------
\subsection{Parametric representation and periods}\label{sec:paramperiods}

For an ordinary scalar graph $\Gamma$ with edge parameters $x_e$, the
parametric representation takes the schematic form~\cite{Vanhove:2014wqa}:
\begin{equation}
 I_\Gamma=\int_{\Delta}
 \frac{\prod_e x_e^{\nu_e-1}\,\Omega_0}
 {\mathcal U^{a}\mathcal F^{b}},
\end{equation}
where $\mathcal U$ and $\mathcal F$ are the first and second Symanzik polynomials and $\Omega_0$ is the projective volume form;  $\Delta$ is the positive orthant defined by $x_e\geq0$.

The important mathematical observation is that the parametric
representation places the Feynman integral in the framework of
relative periods. The integration domain is a simplex in projective
parameter space, while the integrand has algebraic singularities along
the hypersurfaces
\begin{equation}
 \mathcal U=0,
 \qquad
 \mathcal F=0,
\end{equation}
and along the coordinate hyperplanes $x_e=0$. The natural object is
therefore a relative cohomology problem rather than merely an
ordinary integral of elementary functions.

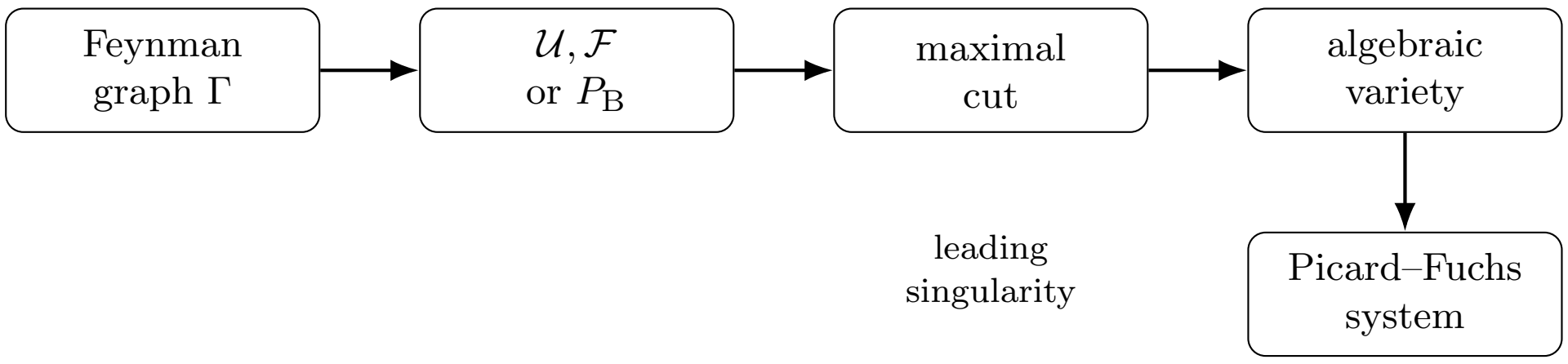
\begin{figure}[t]
\centering
\newlength{\boxw}
\setlength{\boxw}{\dimexpr(\textwidth-24mm)/4-1pt\relax}% 4 boxes + 3 gaps of 8mm
\begin{tikzpicture}[>=Latex,node distance=8mm and 8mm,
  box/.style={draw,rounded corners,align=center,minimum height=10mm,
              minimum width=\boxw,inner sep=2pt,font=\small},
  arrow/.style={->,thick}]
\node[box] (graph) {Feynman\\ graph $\Gamma$};
\node[box,right=of graph] (sym) {$\mathcal U,\mathcal F$\\ or $P_{\rm B}$};
\node[box,right=of sym] (cut) {maximal\\ cut};
\node[box,right=of cut] (var) {algebraic\\ variety};
\node[box,below=of var] (pf) {Picard--Fuchs\\ system};
\draw[arrow] (graph)--(sym);
\draw[arrow] (sym)--(cut);
\draw[arrow] (cut)--(var);
\draw[arrow] (var)--(pf);
\node[below=7mm of cut,align=center,font=\footnotesize] {leading\\ singularity};
\end{tikzpicture}
\caption{A practical route from a Feynman graph to its geometric data.
Parametric and Baikov representations emphasize different aspects of
the same period problem. The maximal cut often gives a direct and
efficient route to the algebraic variety controlling the homogeneous
differential equation.}
\label{fig:geometryroute}
\end{figure}

In modern language, the integral defines a relative period of a
variation of mixed Hodge structure~\cite{bloch,brown,Vanhove:2014wqa}.
In dimensional regularization, the corresponding non-integer powers
lead naturally to twisted relative periods, a point that will become
important below. This viewpoint explains why differential equations
exist and why their singularity structure reflects the geometry of
the graph hypersurface. Figure~\ref{fig:geometryroute} sketches a
practical route from a Feynman graph to this geometric data.

% -------------------------------------------------------------
\subsection{Maximal cuts and leading singularities}\label{sec:maxcuts}
A maximal cut puts a maximal set of propagators on shell~\cite{baikov,lee}. In the Baikov representation, the resulting
integral is governed by an algebraic polynomial, and the leading
singularity is obtained by evaluating the appropriate residue or cut
integral~\cite{baikov}.

For PM integrals the loop-by-loop Baikov representation is
particularly efficient for accessing the maximal cut contribution~\cite{fmg2024,brammer2025,cygravity2024}. 
One integrates one loop at a time and records the resulting Baikov
polynomial on the maximal cut. An algebraic leading singularity can signal a non-trivial
geometric sector, although it does not by itself determine the full
function space of the integral family. Conversely, a family with a
non-polylogarithmic subsector may contain lower-geometry contributions
alongside the genuinely new sector.

Topological complexity and geometric complexity are therefore not
equivalent. The most complicated non-planar four-loop topology, for
example, has an algebraic leading singularity and can acquire
non-trivial geometry through its subsectors rather than through a new
irreducible geometry of its own~\cite{fmg2024}.

\paragraph{A caveat on maximal-cut classifications.}
The diagnostic is necessary but not sufficient, and the reason is worth stating
explicitly, since it limits what a classification of this type can claim. A
maximal cut is taken of a \emph{particular} integral, in practice the corner
integral of the sector, whereas the geometry is a property of the sector as a
whole. Two things can go wrong. First, a sector with several master integrals
can have a corner integral whose maximal cut is $d\log$ while the remaining
masters are not, and are coupled to it in the differential equation; the
corresponding geometry is then invisible in the corner integrand and becomes
manifest only for integrals with dots or auxiliary propagators, which do not
localize on the maximal cut in the naive way. Second, a sector can split into
components that have to be analyzed separately. In the PM setting the natural
example is the parity of the number of linear worldline propagators, which
separates the $b$-type and $v$-type integrals multiplying $b^\mu$ and $v_i^\mu$
in the impulse~\cite{jakobsen2023} and which is recorded sector by sector in
Table~\ref{tab:5PMcatalogue}: the two Calabi--Yau threefolds found at 5PM sit in
opposite parity classes, so an analysis restricted to one class would have found
only one of them. A maximal-cut classification therefore establishes that the
listed geometries \emph{occur}; the statement that nothing further occurs rests
on the completeness of the set of integrals analyzed, and is best cross-checked
against the factorization of the Picard--Fuchs operator of the full
sector~\cite{bargiela2026}.

We now show explicitly how a maximal cut exposes the period geometry, before any
integral is evaluated.

\subsubsection{Local diagnostic: a quartic maximal cut}

It is useful to see explicitly how the preceding discussion works. Consider a one-parameter maximal cut of the form
\begin{equation}
 \Pi(z)=\int_{\Gamma(z)}\frac{dx}{\sqrt{(x-a_1(z))(x-a_2(z))(x-a_3(z))(x-a_4(z))}}.
\end{equation}
For generic $z$ the four roots are distinct. The double cover of the $x$-sphere defined by
\begin{equation}
 y^2=\prod_{i=1}^4(x-a_i(z))
\end{equation}
has genus one. Its first cohomology has rank two, so the corresponding
period vector is two-dimensional. In a suitable basis, one obtains
\begin{equation}
 \frac{d}{dz}
 \begin{pmatrix}\Pi_1\\\Pi_2\end{pmatrix}
 =A(z)\begin{pmatrix}\Pi_1\\\Pi_2\end{pmatrix}.
\end{equation}
The singular points of $A(z)$ occur where two roots collide, namely at the
discriminant locus of the quartic. Thus the differential equation knows about
the degeneration of the algebraic curve.

The geometric mechanism can also be seen directly at the level of a cut
integral. A representative multi-loop cut can be reduced to an algebraic period
of the schematic form
\begin{equation}
 \mathrm{Cut}\,I(x)=x\oint_{\Gamma}\frac{da\,db}{\sqrt{R(a,b,x)}},
\end{equation}
with
\begin{equation}
 R(a,b,x)=ab(ab-x)(a+1)(b+1)\big((a+1)(b+1)-x\big).
\end{equation}
For fixed $b$, the integration in $a$ is over the square root of a quartic polynomial,
\begin{equation}
 y^2=(a-a_1)(a-a_2)(a-a_3)(a-a_4),
\end{equation}
with
\begin{equation}
 a_1=-1,\qquad a_2=\frac{x}{b+1}-1,\qquad a_3=0,\qquad a_4=\frac{x}{b}.
\end{equation}
Thus the first integration already exposes an elliptic curve. The
remaining integration can produce a higher-dimensional period whose
geometry contains this elliptic structure as a substructure. This is a
particularly clear example of how a multi-dimensional Feynman integral
can contain a hierarchy of geometric structures rather than a single
elementary curve.

The practical lesson is that the function space of an integral can be read off
before the integral is evaluated in closed form: the maximal cut and its branch
locus already expose the relevant period geometry, and the Picard--Fuchs
operator then controls the full master-integral sector. This is the basis of
the systematic classifications of Refs.~\cite{Lairez:2022zkj,doran,delacruz2026},
subject to the caveat above on the choice of integral within a sector.

% -------------------------------------------------------------
\subsection{Picard--Fuchs equations: from geometry to computable functions}\label{sec:picardfuchs}

Let
\begin{equation}
 I(z)=\int_{\Gamma(z)}\omega(z)
\end{equation}
be a period depending on a parameter $z$. Differentiation gives
\begin{equation}
 \frac{dI}{dz}=\int_{\Gamma(z)}\frac{\partial\omega}{\partial z},
\end{equation}
plus the appropriate variation of the cycle. Cohomological reduction expresses
derivatives of $\omega$ in a finite basis. Thus
\begin{equation}
 \frac{d}{dz}\bm{I}(z)=A(z)\bm{I}(z),
\end{equation}
or equivalently
\begin{equation}
 \mathcal L_z I(z)=0,
\end{equation}
for a scalar Picard--Fuchs operator $\mathcal L_z$.

For polylogarithmic integrals the singularities of $A(z)$ are often
algebraic points, and in convenient parametrizations they may be
rational. The corresponding solutions are iterated integrals on
punctured algebraic curves. For elliptic, K3 and Calabi--Yau
geometries, the period vector is larger and the relevant differential
equations encode the variation of higher cohomology.

The differential equation encodes the variation of the Hodge structure of the
underlying variety. Its singular points and local exponents provide geometric
invariants.

% -------------------------------------------------------------
\subsubsection{Griffiths--Dwork reduction}

For a family of hypersurfaces defined by a polynomial $P(x,z)$, Griffiths--Dwork
reduction gives a systematic way to reduce derivatives of rational differential
forms modulo exact forms. The result is a finite-dimensional cohomology basis
and hence a differential operator annihilating the periods~\cite{Lairez:2022zkj,
delacruz2026,delacruzvanhove2024}.

For Feynman integrals this programme is complicated by the presence of
the Symanzik factors and, in dimensional regularization, non-integer
powers. A dimensionally or analytically regulated integral is naturally
represented by a twisted differential form. Schematically, the twist
modifies the standard connection by terms of the form
\begin{equation}
\nabla = d+\epsilon\,d\log P\wedge,
\end{equation}
with the precise connection determined by all polynomial factors and
their exponents. The twist is therefore part of the mathematical data
and cannot simply be ignored if one wants an exact differential
operator valid away from special integer dimensions.
The connection must
also retain the specific Symanzik or
Baikov polynomial and all of its
exponents.

Recent work develops an extension of the Griffiths--Dwork pole-reduction method
adapted to the twisted relative periods and derives D-modules for regulated
Feynman integrals. The construction has been illustrated for hypergeometric,
elliptic and Calabi--Yau differential motives~\cite{delacruzvanhove2024}.

Amplitude calculations produce regulated master integrals and differential
equations; algebraic geometry provides an algorithmic interpretation of those
equations as the Gauss-Manin connection on a twisted cohomology bundle.

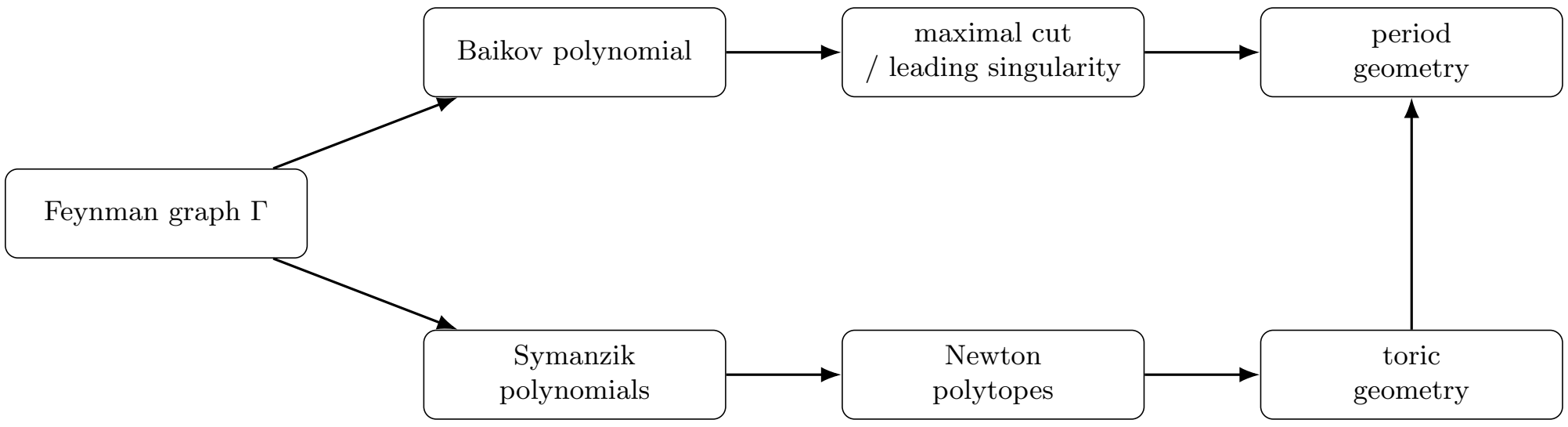
\begin{figure}[!ht]
  \centering
 \scalebox{0.75}{
\begin{tikzpicture}[>=Latex,node distance=8mm and 13mm, box/.style={draw,rounded
  corners,align=center,minimum height=10mm,minimum width=34mm,font=\small},
  arrow/.style={->,thick}] \node[box] (g) {Feynman graph $\Gamma$};
  \node[box,above right=of g] (b) {Baikov polynomial}; \node[box,right=of b] (c)
  {maximal cut\\ / leading singularity}; \node[box,right=of c] (v) {period\\
  geometry}; \node[box,below right=of g] (s) {Symanzik\\ polynomials};
  \node[box,right=of s] (n) {Newton\\ polytopes}; \node[box,right=of n] (t)
  {toric\\ geometry}; \draw[arrow] (g)--(b); \draw[arrow] (b)--(c); \draw[arrow]
  (c)--(v); \draw[arrow] (g)--(s); \draw[arrow] (s)--(n); \draw[arrow] (n)--(t);
  \draw[arrow] (t)--(v); \end{tikzpicture}} \caption{Two complementary routes to
  Feynman-integral geometry. The Baikov/maximal-cut route (top) is directly tied
  to a specific integral family, and to the particular integral chosen within a
  sector: graph $\to$ Baikov polynomial $\to$ leading singularity $\to$
  maximal-cut variety. It is especially effective for identifying elliptic, K3
  and Calabi--Yau sectors in PM scattering. The Symanzik/Newton-polytope route
  (bottom) is more global and combinatorial: graph $\to(\mathcal U,\mathcal
  F)\to$ Newton polytopes $\to$ toric variety $\to$ period geometry. It is
  particularly useful for classifying families and studying convergence,
  reflexivity and possible Calabi--Yau constructions.}
\label{fig:tworoutes}
\end{figure}

% -------------------------------------------------------------
\subsection{Newton polytopes, toric geometry and Feynman
integrals}\label{sec:newtonpolytopes}

By looking at the Newton polytope associated to the parametric
representation of a Feynman integral one can derive  global
information about the possible
algebraic geometry arising in QFT computation, and in particular
identify the appearance of Calabi--Yau geometry. The Newton polytope
being agnostic about the coefficients of the polynomial, this global
analysis is complementary to the local analysis given in the previous sections.

The parametric representation suggests a second geometric route, complementary
to maximal cuts. Instead of studying the zero locus of a polynomial directly,
one studies the convex hull of its monomial exponents.

As a simple illustration of the toric viewpoint, consider the Laurent polynomial
\begin{equation}
 P(x,y)=x+x^{-1}+y+y^{-1}+1.
\end{equation}
Its exponent vectors are
\begin{equation}
 (1,0),(-1,0),(0,1),(0,-1),(0,0).
\end{equation}
The Newton polytope is therefore the diamond
\begin{equation}
 \Delta=\operatorname{Conv}\{(1,0),(-1,0),(0,1),(0,-1)\}.
\end{equation}
The origin is its unique interior lattice point, and the polar polytope is again
a lattice polygon. This is the simplest two-dimensional reflexive-polytope
pattern~\cite{delacruz2026}.

In an actual Feynman problem, $P$ is replaced by a Symanzik polynomial or a
related Laurent polynomial obtained after a change of variables. The important
point is that the Newton polytope can be inspected before solving the integral.
Interior lattice-point data and duality properties can therefore act as a cheap
geometric filter. This is the philosophy behind the systematic classification of
Fano and reflexive polytopes arising from quasi-finite Feynman integrals.

The diagnostic is not a replacement for the maximal cut. Reflexivity provides
the combinatorial input for natural toric Calabi--Yau constructions; it does not
by itself identify the precise period appearing in a particular PM observable.
The two approaches should instead be regarded as complementary.

More generally, for a Laurent polynomial
\begin{equation}
 P(x)=\sum_{m\in\mathbb Z^n}c_m x^m,
\end{equation}
the Newton polytope is
\begin{equation}\label{e:Delta-poly}
 \Delta(P)=\operatorname{Conv}\{m\in\mathbb Z^n\,|\,c_m\neq0\}.
\end{equation}
The Newton polytope retains combinatorial information about the polynomial and
defines a toric variety whose fan is related to the faces of $\Delta$.

For Feynman integrals, the relevant polynomial data are supplied by
the Symanzik polynomials. In the quasi-finite representations studied
in~\cite{delacruz2026}, convergence properties can be related to the
presence of interior lattice points of Minkowski sums of the Newton
polytopes of the graph polynomials.

%%%%%%%%%%%%%%%%%%%%%%%%%%%%%%%%%%%%%%%%%%%%%%%%%%%%%%%%%%%%%%%%%
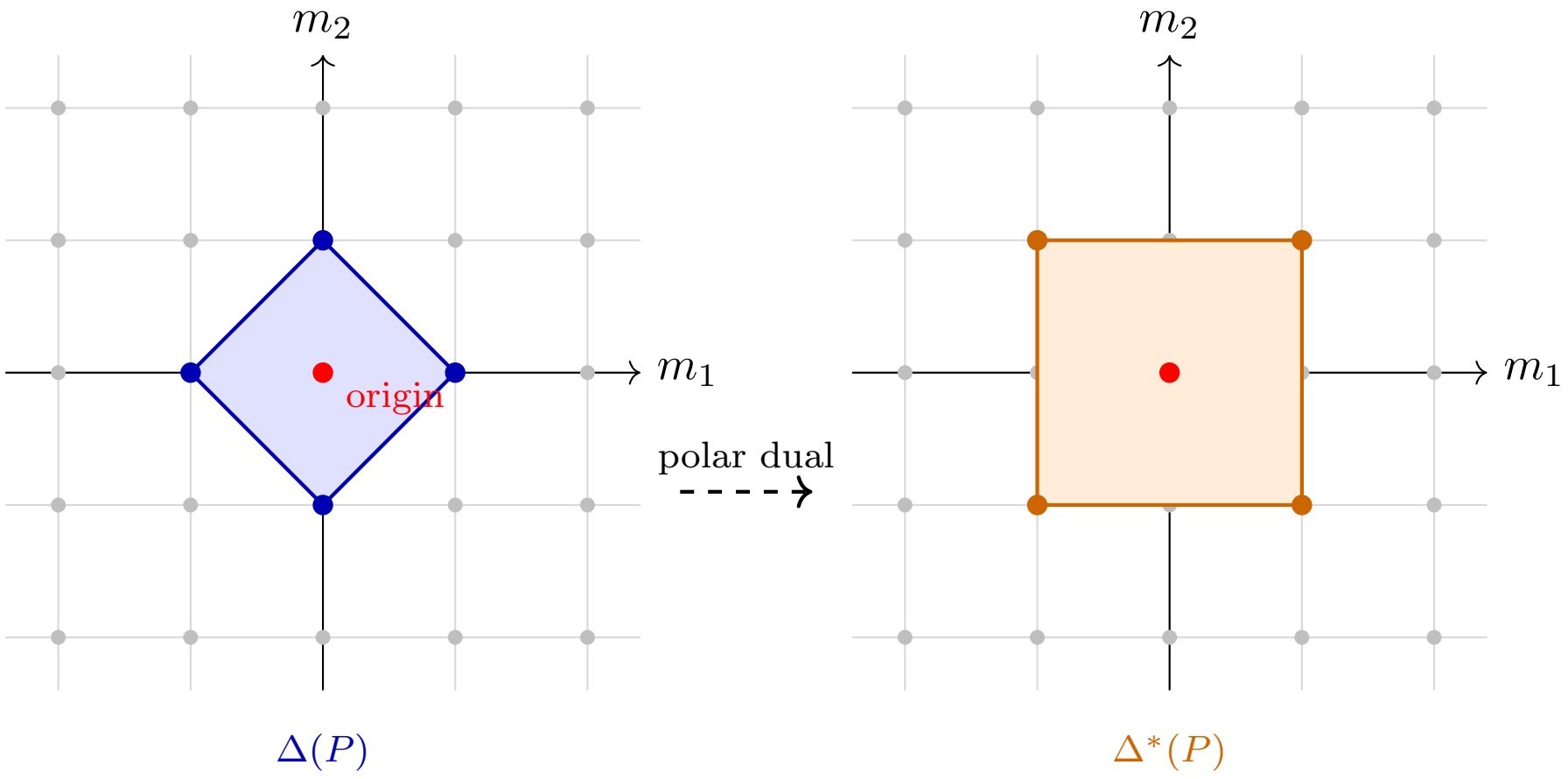
\begin{figure}
  \centering
  \begin{tikzpicture}
  % ---- Left: the Newton polytope Delta itself ----
\begin{scope}
  \draw[step=1,gray!30,thin] (-2.4,-2.4) grid (2.4,2.4);
  \draw[->] (-2.4,0)--(2.4,0) node[right]{$m_1$};
  \draw[->] (0,-2.4)--(0,2.4) node[above]{$m_2$};
  % lattice points, faded
  \foreach \i in {-2,-1,0,1,2}{\foreach \j in {-2,-1,0,1,2}{\fill[gray!50] (\i,\j) circle(1.6pt);}}
  % the polytope Delta = conv{(1,0),(-1,0),(0,1),(0,-1)}
  \fill[blue!12] (1,0)--(0,1)--(-1,0)--(0,-1)--cycle;
  \draw[blue!70!black,thick] (1,0)--(0,1)--(-1,0)--(0,-1)--cycle;
  \foreach \p in {(1,0),(-1,0),(0,1),(0,-1)}{\fill[blue!70!black] \p circle(2.2pt);}
  \fill[red] (0,0) circle(2.2pt);
  \node[below right,red,font=\footnotesize] at (0.05,0.05){origin};
  \node[below,blue!70!black,font=\footnotesize] at (0,-2.6){$\Delta(P)$};
\end{scope}

% ---- Right: the polar dual Delta^* ----
\begin{scope}[xshift=6.4cm]
  \draw[step=1,gray!30,thin] (-2.4,-2.4) grid (2.4,2.4);
  \draw[->] (-2.4,0)--(2.4,0) node[right]{$m_1$};
  \draw[->] (0,-2.4)--(0,2.4) node[above]{$m_2$};
  \foreach \i in {-2,-1,0,1,2}{\foreach \j in {-2,-1,0,1,2}{\fill[gray!50] (\i,\j) circle(1.6pt);}}
  % dual square Delta^* = conv{(1,1),(1,-1),(-1,1),(-1,-1)}
  \fill[orange!15] (1,1)--(1,-1)--(-1,-1)--(-1,1)--cycle;
  \draw[orange!80!black,thick] (1,1)--(1,-1)--(-1,-1)--(-1,1)--cycle;
  \foreach \p in {(1,1),(1,-1),(-1,-1),(-1,1)}{\fill[orange!80!black] \p circle(2.2pt);}
  \fill[red] (0,0) circle(2.2pt);
  \node[below,orange!80!black,font=\footnotesize] at (0,-2.6){$\Delta^{*}(P)$};
\end{scope}

\draw[->,thick,dashed] (2.7,-0.9) -- (3.7,-0.9) node[midway,above,font=\footnotesize]{polar dual};

\end{tikzpicture}
  \caption{The Newton polytope $\Delta$ in~\eqref{e:Delta-poly} and
    its polar polytope.}
  \label{fig:Polytope}
\end{figure}
%%%%%%%%%%%%%%%%%%%%%%%%%%%%%%%%%%%%%%%%%%%%%%%%%%%%%%%%%%%%%%%%%

A polytope is reflexive if it contains the origin as its unique interior lattice
point and its polar dual is again a lattice polytope (see
fig.~\ref{fig:Polytope}). Reflexive polytopes are important because
anticanonical hypersurfaces in the corresponding Gorenstein toric varieties
provide natural constructions of Calabi--Yau varieties~\cite{delacruz2026}.

The work of de la Cruz, Novichkov and Vanhove~\cite{delacruz2026} classifies
Fano and reflexive polytopes arising from quasi-finite Feynman integrals. The
search over graphs with up to ten edges and nine loops found that such cases are
remarkably sparse; in particular, only two two-dimensional reflexive polytopes,
three three-dimensional reflexive polytopes and four three-dimensional Fano
polytopes occur in the corresponding search. The analysis also reveals
connections with del Pezzo surfaces, K3 surfaces and Calabi--Yau threefolds.

The sparsity of reflexive cases across ten edges and nine loops supports the
picture that the geometry of PM integrals is more constrained than their graph
combinatorics.

The two approaches in figure~\ref{fig:tworoutes} answer different questions.
The maximal cut asks which algebraic variety controls the homogeneous solutions
of the differential equation associated with a family. The Newton-polytope
approach asks which geometric structures are already visible from the
combinatorial support of the defining polynomial. Establishing a systematic
dictionary between these descriptions would make it possible to use inexpensive
combinatorial data to anticipate the more detailed geometry exposed by maximal
cuts. The two routes are also complementary in a more specific sense: the
combinatorial analysis is attached to the graph polynomials themselves and is
therefore insensitive to the choice of integral within a sector, which is
precisely the choice on which a maximal-cut classification depends.

% -------------------------------------------------------------
\subsection{Function spaces beyond polylogarithms and geometry-adapted bases}\label{sec:functionspaces}

The geometric hierarchy implies a hierarchy of function spaces. In the
simplest case one obtains logarithms and classical polylogarithms.
Iterated integrals of logarithmic differential forms produce multiple
polylogarithms. When an elliptic curve enters, the basic periods are
complete elliptic integrals and the natural iterated integrals involve
modular forms or elliptic kernels. For K3 and Calabi--Yau families,
the relevant period vectors are associated with higher-rank variations
of Hodge structure, and the resulting iterated-integral function spaces
can be correspondingly richer.

It is useful to distinguish the period itself from iterated integrals built from
it. A Feynman integral may involve a fundamental period $\Pi(z)$ and then
integrals such as
\begin{equation}
 \int^z \Pi(t)\,dt,
 \qquad
 \int^z \Pi(t)\,\log(t)\,dt,
\end{equation}
or more complicated nested integrals. Thus the function space generated by a
geometry can be larger than the vector space of its fundamental periods.

At 5PM this distinction becomes operational. The existence of a
Calabi--Yau threefold predicts new periods, but the final
gravitational observable is assembled from those periods, their
iterated integrals, rational prefactors, logarithms and lower-geometry
sectors. A useful computational basis should therefore be adapted to
the geometry rather than defined solely by the original
master-integral topology.

% -------------------------------------------------------------
\section{Why post-Minkowskian integrals are geometrically special}
% -------------------------------------------------------------

A generic multiloop Feynman integral may depend on many masses and
Mandelstam invariants. Classical two-body scattering is much
simpler. After imposing the classical kinematics, the essential
dimensionless dependence can often be reduced to the single variable
$\gamma$ in~\eqref{e:gamma-def} for some observables like the
scattering angle.
The momentum transfer satisfies
\begin{equation}
 q\cdot p_1=q\cdot p_2=0,
\end{equation}
and the classical integrals contain worldline denominators or, after performing
the time integrations, delta functions such as
\begin{equation}
 \delta(\ell\cdot u_a).
\end{equation}

A representative classical integral has the schematic form~\cite{kalin}
\begin{equation}\label{e:PM-integral}
 I_L(\gamma)=
 \int\prod_{i=1}^L d^D\ell_i\,
 \frac{\prod_a\delta(\ell_a\cdot u_{s_a})}
 {\prod_j P_j(\ell,q)^{\nu_j}\prod_k(2u_{a_k}\cdot\ell_{b_k}+i\varepsilon)^{\rho_k}},
\end{equation}
with $\varepsilon>0$. The precise numerator and propagator powers depend on the
worldline theory and the chosen integral family. Recent work on graph-based
algorithms for worldline EFT integrands provides a complementary perspective on
this structure, by separating the graph-theoretic data encoding propagators,
momentum routing and worldline information from the algebraic numerator, and
develops recursive constructions and canonicalization procedures to reduce the
number of integral sectors required for subsequent IBP
reduction~\cite{Kalin:2026txf}. 

The main focus of this text is complementary: rather than optimizing the
representation and generation of the integrands, we ask which algebraic
varieties and period geometries control the analytic structure of the
resulting integrals.

Classical two-body kinematics therefore singles out a restricted subfamily of
Feynman periods.
The single-scale property turns the differential-equation problem into an
ordinary differential equation in $\gamma$, while the worldline constraints
reduce the effective integration dimension and make maximal-cut analyses
particularly efficient.

% -------------------------------------------------------------
\section{Geometric compression through 5PM}
% -------------------------------------------------------------

The picture so far can be read off from the first appearance, at each PM/loop
order, of a new non-polylogarithmic geometry:
\begin{center}
\begin{tabular}{cccccc}
\toprule
PM order & 1PM & 2PM & 3PM & 4PM & 5PM\\
loop order & 0 & 1 & 2 & 3 & 4\\
\midrule
first identified
& rational & \multicolumn{2}{c}{polylogarithmic}
                     & K3/elliptic & K3, CY$_3$\\
   non-polylogarithmic geometry\\
\bottomrule
\end{tabular}
\end{center}

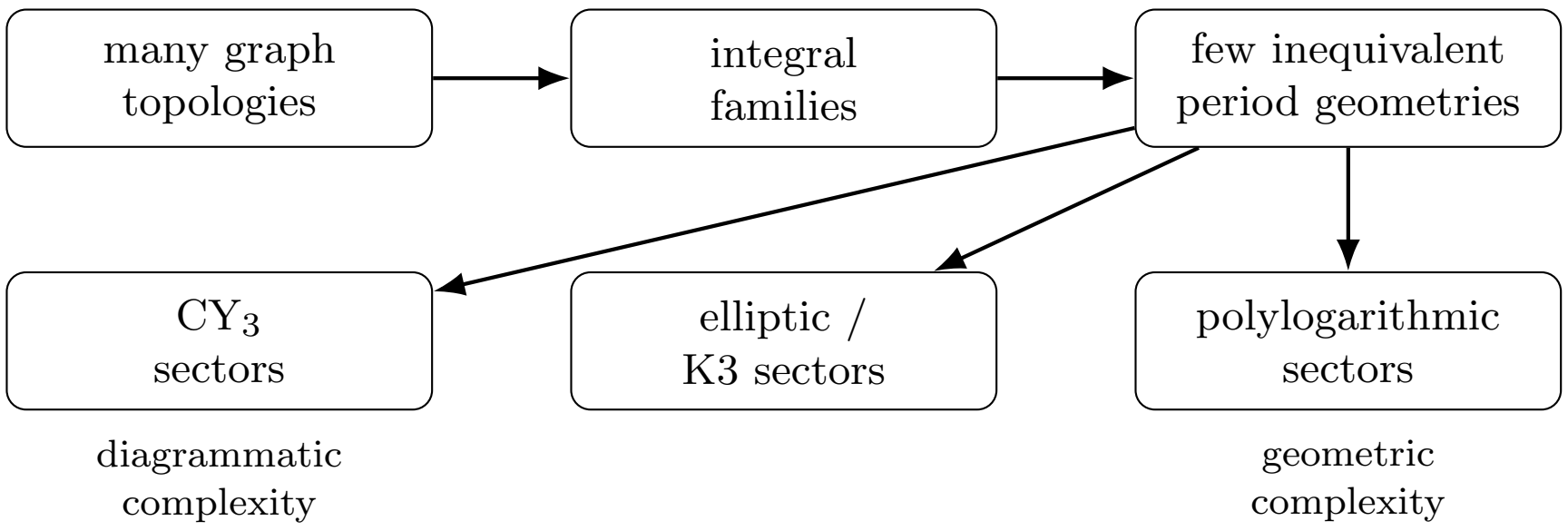
\begin{figure}
\centering
\begin{tikzpicture}[>=Latex,node distance=9mm and 10mm,
  box/.style={draw,rounded corners,align=center,minimum height=10mm,minimum width=31mm,font=\small},
  arrow/.style={->,thick}]
  \node[box] (top) {many graph\\topologies};
  \node[box,right=of top] (fam) {integral\\families};
  \node[box,right=of fam] (geom) {few inequivalent\\period geometries};
  \node[box,below=of geom] (low) {polylogarithmic\\sectors};
  \node[box,left=of low] (ell) {elliptic /\\K3 sectors};
  \node[box,left=of ell] (cy) {CY$_3$\\sectors};
  \draw[arrow] (top)--(fam);
  \draw[arrow] (fam)--(geom);
  \draw[arrow] (geom)--(low);
  \draw[arrow] (geom)--(ell);
  \draw[arrow] (geom)--(cy);
  \node[below=20mm of top,align=center,font=\footnotesize] {diagrammatic\\complexity};
  \node[below=20mm of geom,align=center,font=\footnotesize] {geometric\\complexity};
\end{tikzpicture}
\caption{The geometric-compression principle. Increasing PM order generates many graph topologies, but the number of inequivalent period geometries can remain comparatively small. Lower-geometry sectors continue to occur at higher orders; the diagram is therefore a branching classification rather than a strict hierarchy.}
\label{fig:hierarchy}
\end{figure}

% -------------------------------------------------------------
\subsection{A geometric fingerprint}

Three levels of complexity are worth distinguishing, as illustrated in
figure~\ref{fig:hierarchy}:
\begin{enumerate}
\item the number of graph topologies;
\item the number of integral families and master integrals;
\item the number of inequivalent algebraic geometries controlling the
non-polylogarithmic sectors.
\end{enumerate}

These numbers can be very different, and they are not all equally
meaningful. The first is formalism-dependent: how many topologies one
draws depends on whether the classical dynamics is organized through a
quantum amplitude or directly on the
worldline~\cite{Mogull:2020sak,Jakobsen:2022psy}, and an amplitude-level
enumeration contains many topologies carrying no independent classical
information. The third is intrinsic, and at 5PM it is small: two
Calabi--Yau threefolds and two K3 geometries control the
non-polylogarithmic sectors~\cite{klemm2024,brammer2025}. These remain
counts of classified integral sectors; the content of a given observable
is smaller still, as discussed in Sec.~\ref{sec:obsgeom} below.
Geometry may therefore offer a more efficient classification
principle than graph topology alone.

The numerical compression should not be interpreted as a theorem that
every physical observable is controlled by only four periods, nor as a
statement about the number of master integrals. Rather, it measures
the number of inequivalent non-polylogarithmic geometric sectors
identified in the classified integral families.

A useful fingerprint should also be defined modulo the choices that do not
change the underlying period problem. A change of master-integral basis changes
the representation of the differential system; a reparametrization changes the
coordinate expression of the Picard--Fuchs operator; and a change of period
basis changes the individual solutions and monodromy matrices by the
corresponding basis transformation. By contrast, the underlying algebraic
variety, singular locus up to reparametrization, and monodromy representation up
to conjugation contain more intrinsic information. The fingerprint should
therefore be understood as an equivalence class of geometric data rather than as
a unique list of functions or matrices.

The structural picture becomes concrete in two examples. At 4PM, a three-loop
sector is controlled by a K3 period; at 5PM, a four-loop sector exhibits a
Calabi--Yau threefold
period~\cite{fmg2024,cygravity2024,klemm2024,Driesse:2024feo}. In the
four-dimensional limit $\epsilon=0$, the corresponding homogeneous differential
equations can be identified with the Picard--Fuchs equations of the underlying
period geometries.

% -------------------------------------------------------------
\subsection{The 4PM K3 period}\label{sec:4pm}

%%%%%%%%%%%%%%%%%%%%%%%%%%%%%%%%%%%%%%%%%%%%%%%%%%%%%%%%%%%%%%%%%%
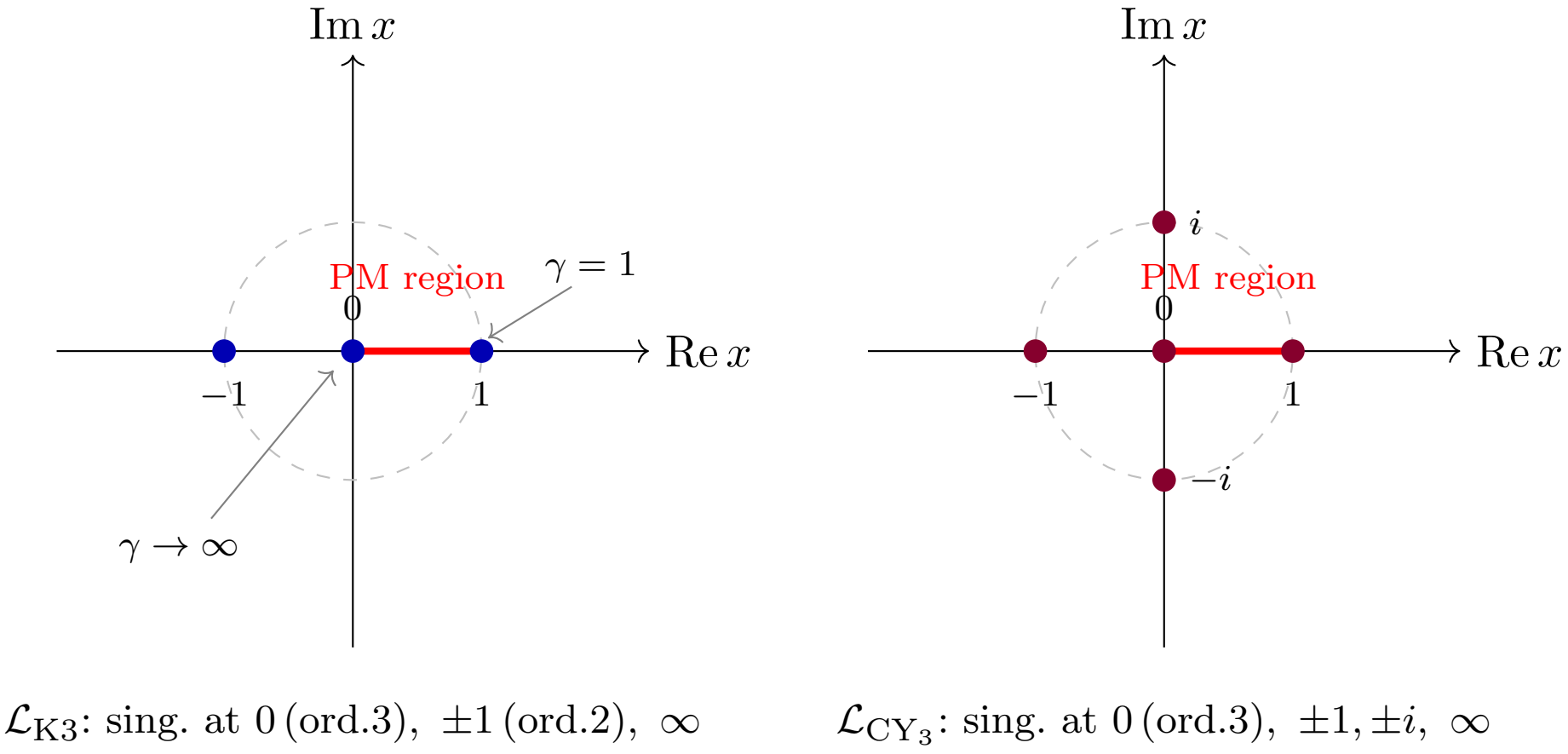
\begin{figure}[tbp]
  \centering
  \begin{tikzpicture}

% ---- Left panel: K3 operator singular locus ----
\begin{scope}
  \draw[->] (-2.3,0)--(2.3,0) node[right]{$\mathrm{Re}\,x$};
  \draw[->] (0,-2.3)--(0,2.3) node[above]{$\mathrm{Im}\,x$};
  \draw[gray!50,dashed] (0,0) circle(1);
  \draw[ultra thick,red] (0,0)--(1,0);
  \fill[blue!70!black] (0,0) circle(2.6pt);
  \fill[blue!70!black] (1,0) circle(2.6pt);
  \fill[blue!70!black] (-1,0) circle(2.6pt);
  \node[font=\footnotesize,red] at (0.5,0.55) {PM region};
  \node[below=2pt,font=\footnotesize] at (-1,-0.05) {$-1$};
  \node[above=2pt,font=\footnotesize] at (0,0.05) {$0$};
  \node[below=2pt,font=\footnotesize] at (1,-0.05) {$1$};
  \node[font=\footnotesize] at (1.85,0.65) {$\gamma=1$};\draw[->,gray,thin] (1.7,0.5)--(1.05,0.1);
  \node[font=\footnotesize] at (-1.35,-1.55) {$\gamma\to\infty$};\draw[->,gray,thin] (-1.1,-1.3)--(-0.15,-0.15);
  \node[below,font=\small] at (0,-2.6){$\mathcal L_{\rm K3}$: sing.\ at $0\,(\mathrm{ord.}3),\ \pm1\,(\mathrm{ord.}2),\ \infty$};
\end{scope}

% ---- Right panel: CY3 operator singular locus ----
\begin{scope}[xshift=6.3cm]
  \draw[->] (-2.3,0)--(2.3,0) node[right]{$\mathrm{Re}\,x$};
  \draw[->] (0,-2.3)--(0,2.3) node[above]{$\mathrm{Im}\,x$};
  \draw[gray!50,dashed] (0,0) circle(1);
  \draw[ultra thick,red] (0,0)--(1,0);
  \fill[purple!70!black] (0,0) circle(2.6pt);
  \fill[purple!70!black] (1,0) circle(2.6pt);
  \fill[purple!70!black] (-1,0) circle(2.6pt);
  \fill[purple!70!black] (0,1) circle(2.6pt);
  \fill[purple!70!black] (0,-1) circle(2.6pt);
  \node[font=\footnotesize,red] at (0.5,0.55) {PM region};
  \node[below=2pt,font=\footnotesize] at (-1,-0.05) {$-1$};
  \node[above=2pt,font=\footnotesize] at (0,0.05) {$0$};
  \node[below=2pt,font=\footnotesize] at (1,-0.05) {$1$};
  \node[right=2pt,font=\footnotesize] at (0,1) {$i$};
  \node[right=2pt,font=\footnotesize] at (0,-1) {$-i$};
  \node[below,font=\small] at (0,-2.6){$\mathcal L_{\rm CY_3}$: sing.\ at $0\,(\mathrm{ord.}3),\ \pm1,\pm i,\ \infty$};
\end{scope}

\end{tikzpicture}
  \caption{Singular loci of the K3 and CY$_3$ Picard--Fuchs operators
in the physical variable $x$. The marked points indicate the finite
singularities; the physical scattering region corresponds to the
appropriate real interval discussed in the text.}
  \label{fig:K3sing}
\end{figure}
%%%%%%%%%%%%%%%%%%%%%%%%%%%%%%%%%%%%%%%%%%%%%%%%%%%%%%%%%%%%%%%%%% 
Before writing the K3 Picard--Fuchs operator, fix precisely
what a \emph{symmetric square} of a differential operator is: it is the
algebraic operation that turns an elliptic building block into a genuine K3
period.

\paragraph{Symmetric square of an operator.}
Let $L$ be a second-order Picard--Fuchs operator with a two-dimensional solution space spanned by $y_1(x),y_2(x)$ --- concretely, the two periods of a one-parameter family of elliptic curves. The three quadratic monomials
\begin{equation}
y_1(x)^2,\qquad y_1(x)\,y_2(x),\qquad y_2(x)^2
\end{equation}
span a three-dimensional space of functions of $x$, and eliminating $y_1,y_2$
order by order yields a single linear differential operator, denoted
$\mathrm{Sym}^2 L$, that annihilates all three of them simultaneously.
Equivalently: if $L$ is the Gauss-Manin connection on the rank-two local system
generated by $(y_1,y_2)$, then $\mathrm{Sym}^2 L$ is the induced connection on
the rank-three local system $\mathrm{Sym}^2(y_1,y_2)$. Consequently,
$\mathrm{Sym}^2 L$ is a third-order operator. Additional symmetries may lead to factorization, but do not
reduce the rank of the symmetric-square local system.

Introduce the dimensionless variable
\begin{equation}
\gamma=\frac12\left(x+\frac1x\right),\qquad 0<x<1,
\end{equation}
which rationalizes the relativistic velocity dependence in the
physical scattering region. A K3 sector can be represented by a master
integral $I_1(x,\epsilon)$ whose leading, four-dimensional piece is
proportional to the K3 period 
\begin{equation}\label{e:I1eps0}
 \left.I_1(x,\epsilon)\right|_{\epsilon=0}
 \propto \varpi_{\rm K3}(x).
 \end{equation}
The period obeys the third-order Picard--Fuchs equation $\mathcal
L_{\rm K3}\varpi_{\rm K3}(x)=0$ with
\begin{equation}
 \mathcal L_{\rm K3}:= \frac{d^{3}}{d x^{3}}+3\frac{3 x^{2}-1}{x(x^{2}-1)} \,\frac{d^{2}}{d x^{2}}+\frac{19 x^{4}-16 x^{2}+1}{x^{2} \left(x^2 -1\right)^{2}}\,\frac{d}{d x}+
   4 \frac{2x^{2}-1}{x \left(x^2 -1\right)^{2}}.
\label{eq:K3PF}
\end{equation}
This equation is irreducible into first-order factors over the
appropriate rational function field~\cite{fmg2024,klemm2024}. Studying
the algebraic geometry of the master integrals appearing in the 4PM problem shows the
appearance of a one-parameter family of  K3 surfaces which
contains a rank-three period sector after the algebraic constraints
and symmetries of the PM problem have been imposed~\cite{klemm2024,Driesse:2026qiz}.

In fact, the K3 operator $\mathcal L_{\rm K3}$
in~\eqref{eq:K3PF} is a symmetric square $\mathcal L_{\rm
  K3}=\mathrm{Sym}^2 \mathcal{L}_2$ of the second order differential
operator\footnote{If $L=\frac{d^2}{dx^2}+a_1(x) \frac{d}{dx}+a_0(x)$
  its symmetric square is $\mathrm{Sym}^2 L=\frac{d^3}{dx^3}+3a_1(x)
  \frac{d^2}{dx^2}+
  \left(2a_1(x)^2+\frac{da_1(x)}{dx}+4a_0(x)\right)\frac{d}{dx}+
  4a_1(x)a_0(x)+2\frac{da_0(x)}{dx}$}
\begin{equation}\label{e:L2}
\mathcal{L}_2=\frac{d^2}{dx^2}+\frac{3x^2-1}{x(x^2-1)}\frac{d}{dx}+\frac{1}{x^2-1}\,,
\end{equation}
which has for homogeneous solutions the pair of complete elliptic
integrals of the first kind, in the modulus convention of the
DLMF~\cite{dlmf} \S19.2(ii),
\begin{align}\label{e:Kelliptic}
  K(x)&:=\int_0^1\frac{dt}{\sqrt{1-t^2}\sqrt{1-x^2t^2}},\cr
K'(x)&:= \int_0^1\frac{dt}{\sqrt{1-t^2}\sqrt{1-(1-x^2)t^2}}=K\!\left(\sqrt{1-x^2}\right),
\end{align}
that is, the period pair of the Legendre family of elliptic curves
$Y^2=X(X-1)(X-z)$ at $z=x^2$.

 The  rank-three solution space of $\mathcal L_{\rm
  K3}$  is spanned by
\begin{equation}
K^2(x),\qquad K(x)\,K'(x),\qquad K'^2(x),
\end{equation}
and the $\epsilon=0$ part of the integral in~\eqref{e:I1eps0} is proportional to
the first of these three solutions
\begin{equation}\label{e:I1special}
  I_1(x,\epsilon)|_{\epsilon=0}\propto \varpi_{\rm
  K3}(x)=\left(\frac{2}{\pi}\right)^2 K(x)^2\,.  
\end{equation}
This is a very specific property of the one-parameter elliptic
pencil relevant to the 4PM problem, because a generic K3 surface does
not admit such a rank-three symmetric-square presentation.

Equation~\eqref{e:I1special} illustrates an important point about the language
``elliptic''. The elementary building block is an elliptic period $K(x)$, but
the PM integral naturally probes its square and hence a K3 period. Consequently
the differential equation of the Feynman integral need not be an elliptic
second-order equation. The geometry remembers the larger cohomological
structure. This pattern, in which K3 periods are built from products of elliptic
periods, has also been studied directly at the level of the K3 surface
itself~\cite{Bloch:2014qca}.

% -------------------------------------------------------------
\subsection{The 5PM Calabi--Yau threefold}\label{sec:5pm}

At four loops a genuinely new period appears. For the Calabi--Yau geometry appearing in the 5PM integral families, a convenient holomorphic period at the maximally unipotent point can be written as
\begin{equation}\label{e:periodCY3}
 \varpi_{\rm CY3}(x)= {}_4F_3\!\left(\begin{matrix}\frac12,\frac12,\frac12,\frac12\\1,1,1\end{matrix};x^4\right)
 =\sum_{n=0}^{\infty}\frac{\left(\frac12\right)_n^4}{(n!)^4}x^{4n}.
\end{equation}
The holomorphic period satisfies a fourth-order Picard--Fuchs
equation. This order is characteristic of the four-dimensional period
sector selected by the relevant Calabi--Yau threefold variation. The period
$\varpi_{\rm CY3}(x)$ satisfies the hypergeometric differential
equation\footnote{This is directly obtained in \texttt{Maple} using
  the command \texttt{hyperode(hypergeom([1/2,1/2,1/2,1/2],[1,1,1],$x^4$),f(x))}.}
\begin{equation}
\mathcal L_{\rm CY3}=\frac{d^4}{dx^4}
+\frac{6-14x^4}{x(1-x^4)}\frac{d^3}{dx^3}
+\frac{7-55x^4}{x^2(1-x^4)}\frac{d^2}{dx^2}
+\frac{1-65x^4}{x^3(1-x^4)}\frac{d}{dx}
-\frac{16}{1-x^4} .
\label{eq:CY3PFordinary}
\end{equation}

The fourth-order operator \eqref{eq:CY3PFordinary} is irreducible over the
rational function field and has the standard Calabi--Yau-type properties
identified for this period family~\cite{cygravity2024,klemm2024}. Its solution
space describes the corresponding four-dimensional period sector. In the 5PM
integral problem this period is related to suitable four-loop master integrals
by a change of basis; the precise embedding into the master-integral system is
family- and sector-dependent.

\paragraph{The CY$_3$ period as a Hadamard square of the elliptic period.} The
  operator $\mathcal L_{\rm CY3}$ is related to the same elliptic building block
  as the K3 operator, but through a different, and equally precise, quadratic
  construction: the \emph{Hadamard product} of power series, rather than the
  $\mathrm{Sym}^2$ construction used above for the K3 period. For two power
  series $f(z)=\sum_n a_n z^n$ and $g(z)=\sum_n b_n z^n$, their Hadamard product
  is defined by multiplying Taylor coefficients term by term,
\begin{equation}
(f\star g)(z)=\sum_{n\ge0} a_n b_n\,z^n ,
\end{equation}
rather than convolving them as in an ordinary product.

Note that the period $\varpi_{\rm CY3}(x)$ in~\eqref{e:periodCY3} is
the Hadamard product
\begin{equation}
    \varpi_{\rm CY3}(x)=(f\star f)(x^4)
\end{equation}
of the hypergeometric function
\begin{equation} f(x)={}_2F_1\!\left(\tfrac12,\tfrac12;1;x\right)=\sum_{n\ge0}\dfrac{\left(\frac12\right)_n^2}{(n!)^2}x^{n}\,.
\end{equation}
Notably, this hypergeometric function is the same complete elliptic
integral met when analyzing the K3 at 4PM order (cf.~\cite{dlmf} \S19.5),
\begin{equation}
    f(x)={}_2F_1\!\left(\tfrac12,\tfrac12;1;x\right)=\frac{2}{\pi} K(\sqrt{x})\,.
\end{equation}

The period $\varpi_{\rm K3}(x)$ of the K3 surface arising at 4PM and
$\varpi_{\rm CY3}(x)$ of the Calabi--Yau threefold arising at 5PM are
built from the same Legendre elliptic curve through different
constructions and changes of variable. More precisely,
\begin{equation}
 \varpi_{\rm K3}(x)=f(x^2)^2,\qquad
 \varpi_{\rm CY3}(x)=(f\star f)(x^4).
\end{equation}

The distinction between the two constructions is thus
structural:
\begin{equation}
 \underbrace{\mathrm{Sym}^2\!\left(K,K'\right)\ni K^2}_{\text{K3 period, rank 3}}
 \qquad\text{versus}\qquad
 \underbrace{(f\star f)(x^4) \;=\;{}_4F_3\!\left(\begin{matrix}\frac12,\frac12,\frac12,\frac12\\1,1,1\end{matrix};x^4\right)}_{\text{CY$_3$ period, rank 4}}.
\end{equation}
In this example the Hadamard construction produces an irreducible rank-four
period system, rather than the rank-three symmetric square of the elliptic
system. The corresponding period space contains information that cannot be
reduced to squares of elliptic periods, and the 5PM result cannot be obtained
by merely enlarging the alphabet of elliptic polylogarithms.

% -------------------------------------------------------------
\subsection{A catalogue of the 4PM and 5PM geometries}\label{sec:5pm-catalogue}
\label{sec:catalogue}

Table~\ref{tab:5PMcatalogue} summarizes the results
of~\cite{fmg2024,cygravity2024,klemm2024,brammer2025} (see section~2.2
of~\cite{Schwartz:2026wtm} for a recent discussion) where we collect in one
place the non-polylogarithmic geometries identified in the 4PM and 5PM analyses
obtained in these references, together with the order of their Picard--Fuchs
operator and, where established, the quadratic construction relating them to
elliptic building blocks.

\begin{figure}[h]
\centering
\begin{tikzpicture}[scale=1.0]
\draw[thick] (0,2) -- (4,2) node[right] {$v_1$};
\draw[thick] (0,0) -- (4,0) node[right] {$v_2$};
\foreach \x in {1,3} {
  \draw[decorate,decoration={snake,amplitude=1.3pt,segment length=4pt}] (\x,2) -- (\x,0);
}

\foreach \x in {1,2,3} {
  \filldraw (\x,0) circle (1.5pt);
  \filldraw (\x,2) circle (1.5pt);
}

  \filldraw (2,1) circle (1.5pt);

\draw[decorate,decoration={snake,amplitude=1.3pt,segment length=4pt}]
(1,2) -- (3,0);

\draw[decorate,decoration={snake,amplitude=1.3pt,segment length=4pt}]
(2,0) -- (2,2);

\coordinate (aux) at (2,0);
\node[below=1mm of aux,align=center,font=\footnotesize] (k3) {Example of a K3 from~\cite{klemm2024}};
\end{tikzpicture}
\hfill
\begin{tikzpicture}[scale=1.0]
\draw[thick] (0,2) -- (4,2) node[right] {$v_1$};
\draw[thick] (0,0) -- (4,0) node[right] {$v_2$};
\foreach \x in {1,3} {
  \filldraw (\x,2) circle (1.5pt);
}

\foreach \x in {1,1.5,2.5,3} {
  \filldraw (\x,0) circle (1.5pt);
}

\filldraw (2,0.65) circle (1.5pt);

\draw[decorate,decoration={snake,amplitude=1.3pt,segment length=4pt}]
(1,2) -- (1,0);
\draw[decorate,decoration={snake,amplitude=1.3pt,segment length=4pt}]
(1,2) -- (2.5,0);

\draw[decorate,decoration={snake,amplitude=1.3pt,segment length=4pt}]
(3,2) -- (3,0);
\draw[decorate,decoration={snake,amplitude=1.3pt,segment length=4pt}]
(3,2) -- (1.5,0);

\coordinate (aux) at (2,0);
\node[below=1mm of aux,align=center,font=\footnotesize] (cy3) {Example of a CY3 from~\cite{klemm2024}};
\end{tikzpicture}
\caption{Some topology underlying the diagrams in Table~\ref{tab:5PMcatalogue}: solid lines are the matter worldlines $v_1,v_2$, wavy lines are graviton propagators, including graviton exchange directly between rungs.}
\label{fig:5PM-schematic}
\end{figure}
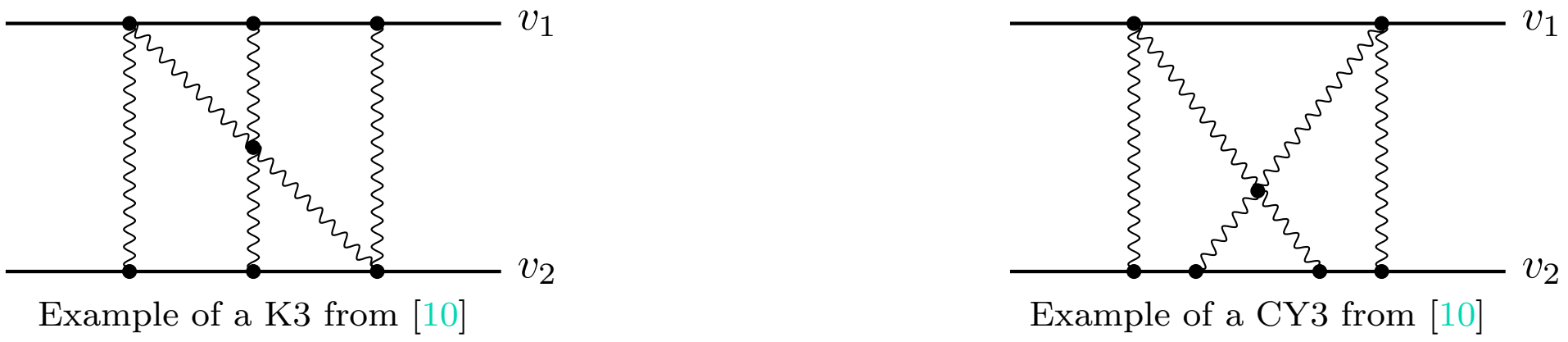

Each entry refers to a specific integral sector within the classical PM integral
families. The topology labels and diagram numbers follow the classifications
of~\cite{klemm2024,brammer2025}. All such diagrams belong to the topology class
--- two matter worldlines connected by graviton propagators, including graviton
exchanges among the internal loop momenta themselves --- which is what survives
the drastic topological reduction for the classical observable.
Figure~\ref{fig:5PM-schematic} shows some topologies arising at 5PM Fig.~1
of~\cite{klemm2024}. The precise topologies --- diagrams 3, 4-6, 37-40 in the
numbering of~\cite{brammer2025} --- are shown in Fig.~1 of~\cite{klemm2024} and
Figs.~4, 5, 6, 8, 9 of~\cite{brammer2025}, and the table below gives the exact
reference for each. 

\begin{table}[h]
\centering
\begin{tabular}{lllll}
\toprule
Geometry & PF order & Variable & Quadratic origin & Where it occurs \\
\midrule
K3 (4PM) & 3 & $z=x^2$ & $\mathrm{Sym}^2\big(\mathcal L_1^{(2)}\big)$ & 3-loop K3 sector~\cite{fmg2024}; reappears \\
 & & & & at 5PM 1SF, diags.\ 4, 5, 6, and \\
 & & & & 5PM 2SF, diags.\ 38, 39~\cite{brammer2025} \\
K3$'$ (5PM) & 3 & $z=x^2$ & $\mathrm{Sym}^2\big(\mathcal L_2^{(2)}\big)$ & 5PM 2SF, diag.\ 40~\cite{brammer2025}, \\
 & & & (Beukers-Peters/Ap\'ery K3~\cite{beukers}) & even parity, Fig.~1 of~\cite{klemm2024} \\
CY$_3$ (5PM) & 4 & $z=x^4/2^{8}$ & $\mathcal L_1^{(2)}\star \mathcal L_1^{(2)}$ & 5PM 1SF, diag.\ 3~\cite{brammer2025}, \\
 & & & (same pencil as the K3) & odd parity, Fig.~1 of~\cite{klemm2024} \\
CY$_3'$ (5PM) & 4 & $z(t)$, & two-curve Hadamard product & 5PM 2SF, diag.\ 37~\cite{brammer2025}, \\
 & & $t=x^2-1$ & & even parity, first found in~\cite{cygravity2024} \\
\bottomrule
\end{tabular}
\caption{Non-polylogarithmic geometries identified in the 4PM and 5PM
analyses considered here. $\mathcal L_1^{(2)}=\theta_z^2-z(\theta_z+\frac12)^2$
is the Picard--Fuchs operator of the Legendre elliptic pencil
$Y^2=X(X-1)(X-z)$ (monodromy $\Gamma_0(4)$); $\mathcal L_2^{(2)}$ is a
different elliptic pencil, given in \eqref{eq:L2}. The K3 and
CY$_3$ sectors in the first and third rows are two quadratic
constructions based on the same elliptic pencil $\mathcal L_1^{(2)}$; K3$'$ and
CY$_3'$ involve different elliptic data. The operator identifications are
understood up to the indicated changes of variable, multiplication by nonzero
rational functions, and algebraic rescaling of the period. Diagram numbers refer to the
classification of~\cite{brammer2025}.}
\label{tab:5PMcatalogue}
\end{table}

The explicit operators are as follows. A gauge-equivalent presentation of
the 4PM K3 operator in~\eqref{eq:K3PF} is
\begin{equation}
\mathcal L_1^{(3)}=(2\theta_z-1)^3+z^2(2\theta_z+1)^3-4z\theta_z(4\theta_z^2+1),\qquad z=x^2.
\end{equation}
We use the Euler derivative operator $\theta_z:=zd/dz$. After the
pullback $z=x^2$, this operator annihilates $x\,\varpi_{\rm K3}(x)$:
its solutions are $x$ times those of $\mathcal L_{\rm K3}$ in
\eqref{eq:K3PF}.
The operator has regular singular points at the locations implied by
the corresponding Riemann scheme. In the physical variable $x$, these
map to the singular points $x=0,\pm1,\infty$ displayed in
Fig.~\ref{fig:K3sing}. The multiplicities and local exponents encode
the corresponding degeneration data. For the second K3, occurring only at 5PM,
\begin{equation}
\mathcal L_{A}^{(3)}=\theta_z^3
-z(2\theta_z+1)\big(17\theta_z^2+17\theta_z+5\big)
+z^2(\theta_z+1)^3,\qquad z=x^2,
\end{equation}
which is precisely the classical Ap\'ery operator for the irrationality of
$\zeta(3)$. After monic normalization, it equals
$\mathrm{Sym}^2\big(\mathcal L_2^{(2)}\big)$ with~\cite{Beukers2003}
\begin{equation}
\mathcal L_2^{(2)}=\theta_z^2
-\tfrac z2 \big(68\theta_z^2+34\theta_z+5\big)
+z^2\big(\theta_z+\tfrac12\big)^2.
\label{eq:L2}
\end{equation}
Its smooth model is the Beukers-Peters K3 surface~\cite{beukers}, of Picard rank 19. For the first CY$_3$, already presented as $\mathcal L_{\rm CY3}$ in \eqref{eq:CY3PFordinary} above,
\begin{equation}
\mathcal L_1^{(4)}=\theta_z^4-2^{8}z\big(\theta_z+\tfrac12\big)^4,\qquad z=x^4/2^8.
\end{equation}
After the rescaling $w=2^8z=x^4$, this operator is the Hadamard square
of the Legendre operator $\theta_w^2-w(\theta_w+\tfrac12)^2$,
as discussed above.
Finally, the second CY$_3$ was originally obtained from a Baikov double cover $U^2=P$ with an apparent, non-Calabi--Yau-type singularity; 
after the rational change of variables
\begin{equation}
 z=-\frac{t^2}{2^{12}(1+t)},\qquad t=x^2-1,
\end{equation}
its Picard--Fuchs operator becomes~\cite{klemm2024}
\begin{align}
\mathcal L_2^{(4)}={}&\theta_z^4-2^{30}z^3\big(\theta_z+\tfrac12\big)^4-2^{4}z\big(192\theta_z^4+128\theta_z^3+112\theta_z^2+48\theta_z+7\big)
\cr
&+2^{14}z^2\big(192\theta_z^4+256\theta_z^3+208\theta_z^2+64\theta_z+7\big),
\end{align}
with topological data $\chi=80$, $\kappa=4$. This operator is also a Hadamard
product, but of two elliptic curves belonging to a two-parameter family rather
than two copies of the same pencil.

\paragraph{The Feynman integrals themselves.} Beyond the differential
equation, each geometry also arises directly as the leading
singularity of an explicit representation integral in~\eqref{e:PM-integral}. 

For diagram 3 --- the corner integral of the CY$_3$ sector, odd parity ---
rationalizing all but one square root in the maximal cut gives the explicit
period-defining integral
\begin{equation}
\mathrm{LS}(\mathcal I_3)\ \propto\ \frac{\epsilon\,x^2}{|q|\sqrt{x^2-1}}\int\frac{dt_1\,dt_2\,dt_3}{\sqrt{P_8(t_1,t_2,t_3)}},
\end{equation}
\begin{align}
P_8(t_1,t_2,t_3)={}&-t_2^2t_3^2(t_1^2-1)^2(1-x^6)+2t_2t_3^3(t_1^2-1)(t_1^2+t_2^2)\,x(1+x^4)
\cr
&+\Big(4t_1^2t_2^2-t_2^2t_3^2(t_1^2+3)(t_1^2-1)-t_3^4(t_1^2+t_2^2)^2\Big)x^2(1-x^2)
\cr
&+4t_2t_3(t_1^2+t_2^2)(t_1^2+t_3^2)\,x^3,
\end{align}
a polynomial of overall degree eight that is quartic in each of the three integration variables --- exactly the condition $m=2(n+1)$, $n=3$, that identifies a three-dimensional Calabi--Yau period~\cite{brammer2025}. For diagram 37, the CY$_3'$ corner (even parity),
\begin{align}
\mathrm{LS}(\mathcal I_{37})&\ \propto\ \frac{x}{q^2}\int\frac{dt_1\,dt_2\,dt_3}{\sqrt{Q_8(t_1,t_2,t_3)}},\cr
Q_8&=(t_1-1)^2(t_2-1)^2(t_1t_2+t_3^2)^2(1-x^2)^2-64x^2t_1^2t_2^2t_3^2(t_1+t_2-1).
\end{align}
Finally, for diagram 40, the second K3 (even parity),
\begin{equation}
\mathrm{LS}(\mathcal I_{40})\ \propto\ \frac{x^2}{x^2-1}\int\frac{dt_1\,dt_2}{\sqrt{\big(x(1+t_1)(t_1+t_2^2)-(1+x^2)t_1t_2\big)^2-4x^2t_1^2t_2^2}},
\end{equation}
manifestly a period integral over a two-variable, degree-six polynomial,
matching the geometry of a K3 surface. These three leading-singularity integrals
were obtained via the loop-by-loop Baikov method of~\cite{fmg2024,brammer2025}
and provide an independent, integral-representation cross-check of the
Picard--Fuchs operators $\mathcal L_1^{(4)}$, $\mathcal L_2^{(4)}$ and $\mathcal
L_A^{(3)}$ quoted above.

% -------------------------------------------------------------
\subsection{The same elliptic curve in gravitational-wave scattering}\label{sec:gwscattering}

Geometric compression is not specific to the two-body problem. The scattering of
a gravitational wave off a Schwarzschild or Kerr black hole, computed in
worldline quantum field theory and matched to black-hole perturbation theory, is
another single-scale problem. In the rest frame of the black hole the master
integrals depend only on
\begin{equation}\label{e:yGW}
y=\sin\frac{\vartheta}{2},\qquad q^2=-4\omega^2y^2,
\end{equation}
where $\omega$ is the frequency and $\vartheta$ the scattering angle of the
wave, while the spin enters the integrands
polynomially~\cite{Bautista:2026fcp,bautista2026kerrG5}. The calculation has
now reached four loops, that is
$O(G_N^5)$~\cite{brunello2026g5,bautista2026kerrG5}. Elliptic functions first
appear at three loops~\cite{Bautista:2026fcp,Brunello:2026rdk}, and the
elliptic sector satisfies~\cite{Bautista:2026fcp,bautista2026kerrG5}
\begin{equation}\label{e:LGW}
\mathcal L_{\rm GW}\,\varpi(y)=0,\qquad
\mathcal L_{\rm GW}:=\frac{d}{dy}\,y(1-y^2)\,\frac{d}{dy}-y .
\end{equation}
Comparing with~\eqref{e:L2} and with Table~\ref{tab:5PMcatalogue}, one finds
\begin{equation}
\mathcal L_{\rm GW}=y(1-y^2)\,\mathcal L_2\big|_{x\to y}
=\frac{4}{y}\,\mathcal L_1^{(2)}\big|_{z=y^2}\,.
\end{equation}
The solutions are the complete elliptic integrals $K(y)$ and $K'(y)$
of~\eqref{e:Kelliptic} in the modulus convention used above. Equivalently, in
the parameter convention adopted in the gravitational-wave scattering
literature, they are written $K(y^2)$ and $K(1-y^2)$ in the parameter
convention used in~\cite{Brunello:2026rdk,bautista2026kerrG5}.
The elliptic
curve of gravitational-wave scattering off a black hole is therefore the
Legendre curve $Y^2=X(X-1)(X-y^2)$. It is the same pencil
$\mathcal L_1^{(2)}$ whose symmetric square gives the 4PM K3
period~\eqref{eq:K3PF} and whose Hadamard square gives the 5PM Calabi--Yau
period~\eqref{e:periodCY3}; only the pullback to the physical variable differs,
$x$ with $\gamma=\frac12(x+1/x)$ in the two-body problem and the half-angle
variable $y$ here. The curve
also enters differently. The homogeneous solutions are the two periods
themselves, a rank-two local system, rather than their rank-three symmetric
square, and the functions that occur are particular solutions $q$ of
inhomogeneous equations $\mathcal L_{\rm GW}\,q=-f$ with elliptic-free sources
$f$, of the form $K(y)$ times iterated integrals whose kernels involve
$1/K(y)^2$~\cite{Bautista:2026fcp,bautista2026kerrG5}.

The four-loop differential equations bring no new geometry: they contain two
elliptic sectors, both governed by the same curve as at three
loops~\cite{brunello2026g5,bautista2026kerrG5}, and the boundary constants
require ${\rm Li}_4(1/2)$ in addition to $\pi$, $\log2$ and zeta
values~\cite{brunello2026g5,bautista2026kerrG5}. Spin does not alter the
picture: in the bosonic-oscillator formulation of the spinning worldline, spin
only raises the rank of the tensor integrals, from four to eight, and the master
integrals are those of the non-spinning problem~\cite{bautista2026kerrG5}. At
four loops, where the two-body problem exhibits two K3 surfaces and two
Calabi--Yau threefolds (Table~\ref{tab:5PMcatalogue}), the scattering of a
gravitational wave off a black hole is thus controlled by a single elliptic
curve, the one that underlies the first K3 and the first Calabi--Yau entries of
that table.

% -------------------------------------------------------------
\section{Integral geometry versus observable geometry}\label{sec:obsgeom}
% -------------------------------------------------------------

We now apply the distinction between integral and observable
geometry, introduced above, to the concrete 5PM classification of
Sec.~\ref{sec:catalogue}, which
includes sectors relevant to conservative and dissipative dynamics and
to the 0SF, 1SF and 2SF expansions~\cite{brammer2025}. The appearance of a
Calabi--Yau threefold in one of these sectors establishes that the
corresponding period geometry occurs in the four-loop function space,
but it does not by itself establish that the period survives in a
particular observable after all cancellations, region combinations,
infrared subtractions and matching contributions have been performed.

\subsection{What combines the building blocks}
Which operations stand between an
integral geometry and an observable geometry? Precisely
the operations through which a period can fail to reach the final
answer. Four of them are operative here.

The first is the region decomposition of
Sec.~\ref{sec:cons-rad}. The method of regions determines which scaling
regions of a given topology contribute, and with which weight: a sector
whose maximal cut defines a K3 or Calabi--Yau period may be required in
the potential region while entering differently, or not at all, in the
radiative region, and a conservative observable is only defined once
both, together with the associated memory and tail matching terms, have
been assembled~\cite{Bern:2021yeh,Driesse:2026qiz}.

The second is integration-by-parts reduction, which assigns to each
master integral a coefficient that is a rational function of the
kinematic variable and of the dimensional-regularization parameter
$\epsilon$. This is where the arithmetic of the cancellation happens. A
period can drop out of an observable in at least two distinct ways:
the rational prefactors multiplying the corresponding master may cancel
in the physical linear combination, or they may carry explicit positive
powers of $\epsilon$, so that the non-polylogarithmic part of the master
is never probed at the orders in $\epsilon$ retained in the classical
limit. Neither mechanism is visible at the level of the maximal cut,
which is why the geometric classification cannot settle the question on
its own.

The third is the prescription that defines the classical observable in
the first place. The KMOC construction~\cite{kosower} fixes which
convolution of amplitudes over the on-shell momentum transfer yields the
impulse, while the exponential representation of the $S$-matrix and the
eikonal phase~\cite{Damgaard:2023ttc,Bjerrum-Bohr:2022blt} fix the
subtraction of iterated lower-order interactions discussed in
Sec.~\ref{sec:cons-rad}. Since an iteration is built from products of
lower-loop integrals, this subtraction removes contributions whose
geometry is that of a \emph{lower} PM order, and it is a further reason
why the sector content of a four-loop amplitude is not the function
content of a 5PM observable.

A fourth operation, the projection onto the quantities that are actually
matched, can remove a geometry altogether when the period depends on the
variable that is projected out. Gravitational-wave scattering off a black hole
(Sec.~\ref{sec:gwscattering}) provides an explicit
example~\cite{Bautista:2026fcp,bautista2026kerrG5}. The elliptic part of the
angle-dependent $N$-matrix element has the form $A\,q+B\,q'$, with $A$ and $B$ rational
in $y$ and $q$ a solution of $\mathcal L_{\rm GW}\,q=-f$ with $f$ free of
elliptic functions. After an integration by parts, its projection onto the
partial wave $(\ell,m)$, which is matched to the phase shift of black-hole
perturbation theory, reduces to $\int_0^1dy\,R_{\ell m}(y)\,q(y)$ with
$R_{\ell m}$ a polynomial. The operator $\mathcal L_{\rm GW}$ is formally
self-adjoint, $q$ is regular at $y=0$ and $y=1$, and a polynomial $v_{\ell m}$
with $\mathcal L_{\rm GW}v_{\ell m}=R_{\ell m}$ can be found by an ansatz, so
that
\begin{equation}
\int_0^1dy\,R_{\ell m}\,q
=\int_0^1dy\,(\mathcal L_{\rm GW}v_{\ell m})\,q
=\int_0^1dy\,v_{\ell m}\,\mathcal L_{\rm GW}q
=-\int_0^1dy\,v_{\ell m}\,f .
\end{equation}
The boundary term vanishes because the coefficient
$y(1-y^2)$ of the derivative term vanishes at both endpoints,
while $q$ and $v_{\ell m}$ are regular there.
At the perturbative orders considered, every partial-wave mode is therefore
free of elliptic functions. The resulting
phase shifts can be expressed in terms of rational functions and polygamma
functions of the angular-momentum quantum numbers. The elliptic dependence is
absent from each individual partial-wave coefficient but reappears when the
angular dependence is reconstructed by summing over partial waves. Here the
Picard--Fuchs operator is used not to evaluate the period but to integrate it
away. In the two-body problem the mechanism is not available in this form because the
periods depend on $\gamma$, which remains a parameter of $\chi(E,J)$, and the
passage to angular-momentum space does not act on that variable.

Geometry therefore fixes the admissible function space of each master
integral, while the EFT supplies the region assignment, the reduction
coefficients and the subtraction prescription that decide which of those
functions appear in the observable and in what combination.

This qualification is particularly important for the completed
conservative 5PM calculation at second self-force order. The
spurious potential-region singularity discussed in
Sec.~\ref{sec:cons-rad} is cancelled only after the relevant
radiative and memory contributions are included~\cite{Driesse:2026qiz}.
The resulting conservative impulse and scattering angle contain
multiple polylogarithms together with iterated integrals involving a
K3 period. A separate analysis of the ultraviolet structure argues
that Calabi--Yau and complete-elliptic contributions do not survive in
the \emph{conservative} observable at order $G_N^5$~\cite{bern2026}.

This does not remove the Calabi--Yau geometry from 5PM physics, and the
contrast is sharp. At first self-force order the complete
dynamics --- scattering angle, impulse, radiated energy and recoil --- has
been obtained, and Calabi--Yau periods and their iterated integrals do
appear in these observables~\cite{Driesse:2024feo}; the corresponding
conservative result at the same self-force order is given
in~\cite{Driesse:2024xad}. The same four-loop period geometry is
therefore visible or invisible in the final answer depending on which
observable, and which region, is being computed. This is precisely the
distinction between integral geometry and observable geometry, and it
shows that the distinction cuts both ways: a geometry present in an
integral sector may cancel from one observable while controlling
another.

Thus the schematic implication
\begin{equation*}
\text{CY$_3$ integral sector at 5PM}
\quad\not\Rightarrow\quad
\text{CY$_3$ contribution to every 5PM observable}
\end{equation*}
makes precise the fact that geometry classifies the analytic possibilities of
the integral families before the physical linear combination is formed.

The overall chain from geometry to physics can now be summarized as:
\begin{align*}
\text{Feynman graph} 
&\rightarrow \text{period geometry} 
\rightarrow \text{Picard--Fuchs system} 
\rightarrow \text{master integrals} \\
&\rightarrow \text{amplitude} 
\rightarrow \text{radial action} 
\rightarrow \chi(E,J).
\end{align*}
This chain makes the mathematical content of a high-order PM
calculation more transparent. The scattering angle is a classical
observable, while its analytic representation can retain information
about the cohomology of the Feynman-integral sectors from which it was
assembled.

This also explains why geometric information can be useful before the full
integral is evaluated. Once the singular points of a Picard--Fuchs operator are
known, one can predict the analytic continuation structure. Once the period
basis is known, one can construct numerical solutions by integrating the
differential system. Once the monodromy is understood, one can control analytic
continuation between the physical scattering region and Euclidean or PN
expansion points~\cite{Lairez:2022zkj,doran,delacruzvanhove2024}.

The period data thus carry information that is useful both for understanding the
structure of the answer and for constructing it numerically.

% ---------------------------------------------------------------------
\subsection{The two ends of the physical region: post-Newtonian and Regge limits}
\label{sec:endpoints}

In the variable $\gamma=\tfrac12(x+1/x)$, the physical region is the
interval $0<x<1$ (Fig.~\ref{fig:K3sing}). Its endpoints correspond to
two distinguished regimes: $x=1$ is the post-Newtonian limit
$\gamma\to1$, while $x=0$ is the high-energy (Regge) limit
$\gamma\to\infty$. Both are singular points of the Picard--Fuchs
operators $\mathcal L_{\rm K3}$ and $\mathcal L_{\rm CY3}$.
At $x=0$, the K3 solution space
$\{K^2,KK',K'^2\}$ is the symmetric square of the elliptic
period system and has maximally unipotent monodromy. The CY$_3$
hypergeometric operator likewise has a maximally unipotent
monodromy point at $z=x^4=0$. Consequently, its fundamental
periods grow at most as $\log^2\gamma$ and $\log^3\gamma$,
respectively, up to algebraic prefactors. Iterated integrals of
these periods can exhibit higher logarithmic powers.

This raises two questions for the geometric approach. First, can
the nilpotent part of the monodromy constrain the maximal
logarithmic degree of the high-energy expansion of a given
integral sector, and determine where its genuinely elliptic,
K3 or Calabi--Yau contributions enter? Second, the boundary data
of the differential equations are conventionally fixed at the
post-Newtonian endpoint $x=1$, using the method of
regions~\cite{gonzo2026softwqft}. Can the connection matrix
between the local Frobenius bases at $x=1$ and $x=0$ be used
to determine the high-energy asymptotics from these boundary
data? This would provide a concrete application of monodromy
to the analytic continuation and resummation of classical
gravitational observables~\cite{alessio2025multiH,alessio2026regge}.

% -------------------------------------------------------------
\section{Conclusion and Outlook}
% -------------------------------------------------------------

The modern amplitude approach to classical gravity brings problems that were
traditionally treated separately into a common framework.
The scattering of massive bodies can be described in terms of quantum
amplitudes, reorganized into classical observables, matched to
Hamiltonian and effective-one-body dynamics, and compared with
post-Newtonian, self-force and numerical-relativity descriptions.

The multiloop integrals entering this programme reveal a second layer
of structure: they are not generic multiscale integrals. The classical
limit imposes strong kinematic constraints, and the resulting integral
families define structured relative periods. Maximal cuts and Baikov
representations expose local algebraic varieties controlling their
homogeneous differential equations, while Symanzik polynomials and
Newton polytopes provide complementary global and combinatorial
information.

The 5PM classification makes the resulting compression particularly striking. A
large number of graph topologies reduces to a small set of sectors requiring
independent geometric analysis, and these realize only two K3 surfaces and two
Calabi--Yau threefold geometries~\cite{klemm2024,brammer2025}. How many
topologies one starts from is to a large extent an artefact of the formalism,
and differs between an amplitude-based and a worldline-based organization of the
same classical problem; the list of period geometries is not. The physical
content is more selective still, and is observable- and region-dependent:
Calabi--Yau periods appear in the 5PM observables at first self-force order,
including the radiated energy and recoil~\cite{Driesse:2024feo}, whereas the
\emph{completed} conservative result at second self-force order contains
iterated integrals involving a K3
period~\cite{Driesse:2026qiz,Schwartz:2026wtm}, and Bern et al.\ argue that
Calabi--Yau contributions are absent from the \emph{conservative} observable at
$O(G_N^5)$~\cite{bern2026}.

A different organizing principle suggests itself for
high-order perturbative gravity. Instead of classifying integrals
primarily by topology, one may classify their non-polylogarithmic
sectors by a geometric fingerprint,
\begin{multline*}
\mathcal G(I)
=
\left\{
\text{maximal-cut variety},
\text{Picard--Fuchs system},
\text{singular locus},\right.\cr
\left.\text{period basis},
\text{monodromy}
\right\},
\end{multline*}
understood modulo changes of period basis, integral basis and
kinematic parametrization. Integral families sharing equivalent
geometric data can then be viewed as different realizations of a
common analytic structure.

The Newton-polytope programme points toward an even earlier stage of
such a classification. The Newton polytope of a product is the
Minkowski sum of the Newton polytopes of the corresponding factors.
Consequently, lattice-point and reflexivity tests can be performed
before the full period problem is solved. The observed sparsity of
Fano and reflexive cases in~\cite{delacruz2026} suggests that convex geometry may provide an
efficient pre-classification of candidate Calabi--Yau sectors.

The extension of Griffiths--Dwork reduction to twisted periods given
in~\cite{delacruzvanhove2024} provides a possible algorithmic completion of this
picture. Dimensionally regulated Feynman integrals naturally define twisted
relative periods, and their differential equations can be interpreted as twisted
Gauss-Manin systems. This suggests a programme in which geometric information is
used to constrain differential systems before a large IBP calculation is
completed, rather than assuming that such systems can already be constructed
universally from geometric input.

It is worth being explicit about the epistemic status of the claims
made above, since they do not all rest on the same footing. The
identification of maximal-cut varieties and their Picard--Fuchs systems
for the specific 4PM and 5PM sectors cited above is an
\emph{established} result, obtained by direct computation. The
sparsity of the resulting geometries, and the small number of
inequivalent K3 and Calabi--Yau period geometries relative to the
number of topologies, is an \emph{empirical observation} in the
high-PM catalogues considered here rather than a theorem; and the
statement that no further geometries occur is moreover conditional on
the completeness of the set of integrals analyzed on the maximal cut,
in the sense discussed in Sec.~\ref{sec:maxcuts}. By contrast,
the use of Newton-polytope and reflexivity data to anticipate geometry
\emph{before} a full IBP reduction is performed, and more generally
the prospective, design-stage use of geometry advocated below, remains
a \emph{proposed research programme}: it is motivated by the results
above but has not itself been demonstrated at the scale of a full 5PM
calculation.

This classification nonetheless has a precise scope. The period geometry of an
individual master integral is not the same as the analytic content of a physical
observable. At high PM order, potential and radiative regions, iterations,
infrared subtractions and matching conditions can combine different sectors in
essential ways, as illustrated above by the 5PM/2SF cancellation of a spurious
potential-region singularity. Geometry classifies the analytic building blocks.
The combination that enters a given observable is fixed by the region
decomposition, the IBP coefficients and the subtraction prescription.

The two ends of the physical interval, the post-Newtonian and the Regge limits,
are both singular points of the Picard--Fuchs systems. The Regge end is
presently understood only at leading logarithmic accuracy, where no K3 or
Calabi--Yau geometry appears (Sec.~\ref{sec:regge}). Relating the monodromy data
at $x=0$ to the high-energy logarithms, and to the even-PM-order logarithms
that the forward EFT does not capture, is a concrete test of the geometric
programme (Sec.~\ref{sec:endpoints}).

A second limitation concerns the meaning of the PM series itself. The classical
observable should not be identified, without qualification, with its
term-by-term expansion in $G_N$. Depending on the observable and kinematic
regime, the PM coefficients may form a convergent Taylor expansion, an
asymptotic series admitting a Borel-type completion, or the weak-field expansion
of an independently known exact classical object. The all-order Schwarzschild
metric and geodesic observables provide an explicit realization of the last
possibility~\cite{mougiakakos2024,geodesics2024}, as does the all-loop
resummation of probe amplitudes into an on-shell action in theories without
messenger self-interactions~\cite{bautista2026hidden}, while the high-energy impulse
provides an example of the second type~\cite{saavedra2026,Damgaard:2026zqj}.
The geometric programme should therefore regard the period data as organizing
perturbative building blocks, while the physical target is the classical
observable together with its analytic completion when that completion is known.

The long-term goal is to bring geometric information to the design stage of the
IBP approach, currently the main computational bottleneck in higher-order
calculations: can it guide the choice of integral families, adapted
master-integral bases and the structure of differential systems before the
reduction is carried out? Schematically,
\begin{equation*}
\text{topology}
\longrightarrow
\text{geometry}
\longleftrightarrow
\text{observable}.
\end{equation*}

Combinatorial structure may offer a complementary route. In the probe limit, the
labeled-tree representation of Sec.~\ref{sec:cayley} exposes cancellations
between graphs and integral identities that are no longer manifest after IBP
reduction, while its generating-function resummation avoids the reduction
altogether~\cite{bautista2026hidden}. Whether a comparable organization survives
the graviton self-interactions of Einstein gravity remains an open question. A
concrete next step is to establish systematic maps between Baikov/maximal-cut
varieties and Newton-polytope data, and to determine how stable the resulting
geometric fingerprints are under changes of integral basis, dimension and
kinematic specialization. This would help turn the present classification into a
predictive tool for selecting integral families and anticipating their function
spaces.

An important extension concerns finite-size and higher-derivative worldline
interactions. Tidal operators and couplings involving higher powers of the
curvature modify the propagator and numerator structures and introduce new
integral families~\cite{Correia:2026utp}. Gravitational-wave scattering off a
Kerr black hole provides a first data point: through $O(G_N^5)$, spin operators
up to quartic order only raise the rank of the tensor integrals, while the
quadratic-in-curvature operators, including absorptive ones, contribute only at
tree level. The elliptic curve of the non-spinning problem remains the only
non-polylogarithmic geometry~\cite{bautista2026kerrG5}
(Sec.~\ref{sec:gwscattering}). Likewise, the two-body scattering angle at 4PM
and quadratic order in spin is expressed through polylogarithms and complete
elliptic integrals~\cite{ahmed2026spin4pm}. A systematic classification along the lines of
Sec.~\ref{sec:catalogue} would establish whether these interactions introduce
genuinely new period geometries or enlarge the existing function spaces.

A related question concerns quantum corrections to physical observables. From
the geometric viewpoint, these corrections enlarge the set of graph polynomials
and integral families. It is natural to ask whether their associated Newton
polytopes and maximal-cut geometries form recognizable extensions of the
Einstein-gravity catalogue. A systematic answer would provide a geometric
classification of the function spaces arising in quantum gravity. We regard this
as an open direction rather than an established extension of the 4PM/5PM
classification discussed above.

% -------------------------------------------------------------
\section*{Acknowledgements}
I thank the organizers, Laurent Baulieu, Karim Benakli, Victor Godet and Eliezer
Rabinovici, for the invitation to lecture at the \textit{Advanced Summer School
in Quantum Field Theory and Quantum Gravity} at ICISE, Quy Nhon. I thank Emil
Bjerrum-Bohr, Poul Damgaard and Ludovic Plant\'e for the collaborations on which
these lectures are based, and for shaping my understanding of amplitude
techniques for classical observables. I also thank Poul Damgaard, Stefano De
Angelis, Vittorio Del Duca, Jan Plefka and Benjamin Sauer for comments that helped improve this
text. This work was supported by the Agence Nationale de la Recherche (ANR)
under the grant Observables (ANR-24-CE31-7996).
  
\section*{Use of A.I.}  
Generative AI tools (ChatGPT and Claude) were used to assist with drafting,
language editing and improving the readability of this manuscript. The author
takes full responsibility for the scientific content and conclusions.
% -------------------------------------------------------------

\end{document}